\documentclass{aastex631}
\usepackage{amsmath,amssymb,graphicx,booktabs,xurl}
\graphicspath{{figures/}}
\newcommand{\kms}{\mathrm{km\,s^{-1}}}
\newcommand{\kpc}{\rm{kpc}}
\newcommand{\pmin}{P_{\mathrm{1kpc}}}
\newcommand{\punb}{P_{\mathrm{unb}}}
\newcommand{\ebv}{E(B-V)}
\begin{document}
\title{Hypervelocity Stars in \textit{Gaia} DR4:
A Closer Look at RVS Spectra, Epoch Astrometry,
and Galactic Center Origin}
\author{Haozhu Fu}
\affiliation{Department of Astronomy, School of Physics, Peking University, Beijing 100871, China}
\affiliation{Kavli Institute for Astronomy and Astrophysics, Peking University, Beijing 100871, China}
\author{Yang Huang}
\affiliation{School of Astronomy and Space Science, University of Chinese Academy of Science, Beijing 100049, China}
\affiliation{National Astronomical Observatory, Chinese Academy of Sciences (CAS), Beijing 100101, China
}
\author{Huawei Zhang}
\affiliation{Department of Astronomy, School of Physics, Peking University, Beijing 100871, China}
\affiliation{Kavli Institute for Astronomy and Astrophysics, Peking University, Beijing 100871, China}
\author{Shunhong Deng}
\affiliation{School of Astronomy and Space Science, University of Chinese Academy of Science, Beijing 100049, China}
\author{Xiangyu Li}
\affiliation{School of Astronomy and Space Science, University of Chinese Academy of Science, Beijing 100049, China}
\affiliation{National Astronomical Observatory, Chinese Academy of Sciences (CAS), Beijing 100101, China
}
\author{Qikang Feng}
\affiliation{Department of Astronomy, School of Physics, Peking University, Beijing 100871, China}
\affiliation{Kavli Institute for Astronomy and Astrophysics, Peking University, Beijing 100871, China}
\author{Yongkang Sun}
\affiliation{School of Astronomy and Space Science, University of Chinese Academy of Science, Beijing 100049, China}
\affiliation{National Astronomical Observatory, Chinese Academy of Sciences (CAS), Beijing 100101, China
}

\correspondingauthor{Yang Huang and Huawei Zhang}
\email{huangyang@ucas.ac.cn and zhanghw@pku.edu.cn}

\begin{abstract}
Hypervelocity stars (HVSs) originating from the Galactic Center (GC) provide valuable probes of the stellar environment around the central supermassive black hole and the gravitational potential of the Milky Way. However, spurious radial velocities (RVs) and underestimated parallaxes remain major sources of contamination in Gaia-based HVS searches.
Taking advantage of the newly available RVS spectra and epoch astrometry in \textit{Gaia} DR4, we conduct a systematic search for HVSs with particular attention to the reliability of their measured RVs and parallaxes. Starting from over 84 million sources with RV measurements,
we select 727 HVS candidates after applying kinematic and astrometric quality cuts.
Through visual inspection of their combined epoch Radial Velocity Spectrometer (RVS) spectra, we retain 161 candidates with clearly identifiable Ca II triplet absorption lines consistent with their catalog RVs. Backward orbital integration identifies 11 candidates with probabilities exceeding 20\% of crossing the Galactic disk within 1 kpc of the GC over the past 100 Myr, five of which
have Monte Carlo realizations with disk-crossing positions within 100 pc of the GC. Given their small parallaxes ($\varpi\sim0.1$ mas), we further constrain their distances through isochrone fitting and investigate potential astrometric contamination by examining individual along-scan measurements and nearby sources. Although some candidates are no longer classified as gravitationally unbound after these analyses, their reconstructed orbits all remain consistent with a possible GC origin. This orbital compatibility is also largely insensitive to variations in the adopted Galactic potential and Galactic constants. Our results demonstrate the importance of direct spectroscopic examination and epoch astrometric analysis in identifying reliable HVS candidates and provide promising targets for investigating stellar ejection from the GC.
\end{abstract}

\section{Introduction}\label{sec:intro}
Hypervelocity stars (HVSs) are stars whose velocities exceed the local escape velocity of the Milky Way. One of the most powerful mechanisms for producing HVSs is the Hills mechanism \citep{Hills1988}, in which a stellar binary passing close to the supermassive black hole (SMBH) at the Galactic Center (GC) is tidally disrupted. One component can be captured by the SMBH, while the other is ejected at velocities reaching $\sim1000\,\kms$ or higher. 

HVSs originating from the GC provide valuable insights into the stellar population and dynamical environment around the SMBH, as well as the gravitational potential of the Milky Way \citep{Brown2015a,Yu2007,Gnedin2005,Rossi2017}. Alternative production mechanisms include dynamical interactions with a binary SMBH \citep{Yu2003,Cao2025}, supernova-induced stellar ejections \citep{Blaauw1961,Wang2009,Shen2018,El-Badry2023}, dynamical encounters between stars, compact objects and intermediate-mass black holes in stellar clusters \citep{Gvaramadze2009,Cabrera2023,Evans2025,Huang2025}, and tidal disruption of satellite galaxies \citep{Abadi2009}. These mechanisms are expected to leave distinct spatial, kinematic, and stellar-population signatures.

Since the discovery of the first HVS by \citet{Brown2005}, extensive searches have been conducted using spectroscopic surveys. Early searches primarily targeted early-type stars with extreme radial velocities (RVs) in the Galactic halo \citep{Brown2015a,Zheng2014,Huang2017,Li2018}. The discovery of S5-HVS1, an A-type star with a Galactocentric velocity of approximately $1700\,\kms$ and a trajectory pointing back to the GC, provided particularly compelling evidence for stellar ejection from the GC \citep{Koposov2020}. However, the origins of most HVS candidates remain poorly constrained owing to uncertainties in their distances and trajectories.
% TODO: Add the Brown (2005) BibTeX entry and citations to the early spectroscopic searches from the reference library.

The advent of \textit{Gaia} has opened a new avenue for searching for HVSs by providing precise astrometric measurements for a large number of stars. Unlike traditional spectroscopic searches that primarily target early-type stars with extreme RVs in the Galactic halo, \textit{Gaia} enables the identification of HVSs with large tangential velocities, including stars belonging to different stellar populations. With the successive releases of \textit{Gaia} astrometric and RV measurements, systematic searches for HVSs based on their six-dimensional (6D) phase-space information have become possible.

\textit{Gaia} DR3 \citep{GaiaCollaboration2023a} provides RV measurements for approximately 34 million stars, representing a nearly fivefold increase over \textit{Gaia} DR2. Using these data, \citet{Marchetti2022} conducted a systematic search for HVSs and obtained a sample of 414 stars with reliable astrometric and spectroscopic measurements and Galactocentric velocities exceeding $500\,\kms$. By selecting stars with large Galactocentric radial velocities and integrating their orbits backward in time, this study identified two candidates whose trajectories cross the Galactic disk within 1 kpc of the GC. Subsequently, \citet{Liao2023} performed a similar search using \textit{Gaia} DR3 data and identified two other HVS candidates whose backward-integrated trajectories cross the Galactic disk within 1 kpc of the GC.

Despite these advances, systematic searches for HVSs based on \textit{Gaia} data remain subject to two major observational limitations. First, the volume over which HVSs can be reliably identified is largely limited by the precision of \textit{Gaia} parallax measurements. Since the inferred tangential velocity is directly proportional to the adopted distance, even a small underestimation of the parallax can lead to a substantial overestimation of the tangential velocity for distant stars. Consequently, selecting stars with extreme inferred velocities may preferentially select sources with underestimated parallaxes. By comparing HVS candidates identified in \textit{Gaia} DR2 and DR3, \citet{Scholz2024} found that many candidates selected from \textit{Gaia} DR2 exhibit larger parallaxes and consequently lower inferred tangential velocities in \textit{Gaia} DR3. Spurious proper motions and parallaxes, particularly in crowded fields toward the GC, remain important sources of contamination in HVS samples.

Second, owing to the limited sensitivity of the Radial Velocity Spectrometer (RVS), \textit{Gaia} DR3 RV measurements are largely restricted to stars with $G_{\rm RVS}\lesssim14$, limiting the volume over which full 6D phase-space information is available, particularly for faint, distant, or heavily extincted stars. To overcome this limitation, large-scale spectroscopic surveys and targeted follow-ups can provide complementary RV measurements to search for HVSs \citep{Sun2025,Carballo-Bello2025,Bhat2026}. Using \textit{Gaia} astrometry and DESI RV measurements \citep{DESICollaboration2026}, \citet{Deng2026} identified an HVS candidate with a possible GC origin. Alternatively, \citet{Fu2025} employed RR Lyrae stars as independent distance indicators and searched for HVS candidates based on their Galactocentric tangential velocities, without requiring parallax or RV measurements, thereby substantially extending the search volume.

\textit{Gaia} DR4, based on 66 months of observations compared with 34 months for \textit{Gaia} DR3, represents a major improvement in both astrometric and spectroscopic measurements \citep{GaiaCollaboration2026b}. For stars with $9\lesssim G\lesssim14$, the typical formal parallax uncertainty decreases from approximately 0.02 mas in \textit{Gaia} DR3 to 0.01 mas in \textit{Gaia} DR4, while the proper motion uncertainty decreases from approximately 0.02 to 0.005 mas yr$^{-1}$ \citep{Hernandez2026}. Meanwhile, the limiting magnitude for valid source-level RV measurements extends from $G_{\rm RVS}\sim14$ to $\sim16$, increasing the number of stars with valid RV measurements from approximately 33.8 million to 84.7 million \citep{Sartoretti2026}. These improvements substantially extend the volume over which HVSs can be reliably identified. Moreover, \textit{Gaia} DR4 provides epoch RVS spectra and epoch astrometry, enabling detailed investigations of the reliability of individual spectroscopic and astrometric measurements \citep{Blomme2026,Sartoretti2026,Hernandez2026}.

Theoretical studies have also investigated the population of HVSs expected to be detectable in successive \textit{Gaia} data releases. By modeling stellar ejections through the Hills mechanism and accounting for the \textit{Gaia} selection function, \citet{Evans2022a,Evans2022b} demonstrated that the number of detectable HVSs depends strongly on the stellar initial mass function and the HVS ejection rate in the GC. Based on the absence of high-confidence HVSs in \textit{Gaia} DR2 and EDR3 and the discovery of S5-HVS1, \citet{Evans2022b} predicted $0.8\pm0.7$ and $4.9_{-3.7}^{+11.2}$ HVSs with precise astrometry and RV measurements in \textit{Gaia} DR3 and DR4, respectively. Using the non-detection of fast HVSs in \textit{Gaia} DR3 to update the constraints on the GC stellar population and HVS ejection rate, \citet{Marchetti2022} further predicted an upper limit of 16 on the number of HVSs with Galactocentric velocities exceeding $700\,\kms$ and precise astrometric measurements that could be identified in the \textit{Gaia} DR4 RV catalog.

Motivated by these advances and theoretical predictions, we conduct a systematic search for HVSs using \textit{Gaia} DR4, with particular attention to those with a possible GC origin. Through visual inspection of RVS spectra and analysis of epoch astrometry, we further examine the reliability of their RVs and parallaxes. This paper is organized as follows. Section~\ref{sec:sample} describes the sample selection and orbital analysis. Section~\ref{sec:results} presents the HVS candidates, including 11 candidates with a possible GC origin. In Section~\ref{sec:discussion}, we investigate their distances, metallicities, revisit previously reported DR3 HVS candidates, possible satellite galaxy origins, and examine the effects of different Galactic potentials and solar parameters. Section~\ref{sec:conclusions} summarizes our findings.

\section{Sample Selection and Methods}\label{sec:sample}
\subsection{Parent catalog and quality cuts}
Our parent sample consists of 84,325,724 sources with RV measurements in the \textit{Gaia} DR4 catalog. We use the \texttt{tentative\_parallax\_bias} given by the catalog to correct the zero-point of parallax measurements:
\begin{equation}
\varpi_{\rm corrected}=\varpi_{\rm catalog}-\varpi_{\rm bias}.
\label{eq:zpt}
\end{equation}
Requiring positive, finite corrected parallaxes and finite 6D phase-space measurements leaves 77,984,772 sources for the initial kinematic analysis.

Then, we transform the stellar velocities into the Galactocentric frame, adopting a solar peculiar motion relative to the local standard of rest of $[U_{\odot},\,V_{\odot},\,W_{\odot}]=[7.01,\,10.13,\,4.95]\,\kms$ \citep{Huang2015}, a circular velocity at the solar radius of $V_{\rm c}(R_\odot)=234\,\kms$ \citep{Zhou2023}, and solar Galactocentric coordinates of $R_\odot=8.2\,\rm kpc$ and $Z_\odot=25\,\rm pc$ \citep{Bennett2019}. We retain sources whose nominal Galactocentric velocities, $v_{\rm GC}$, exceed the escape velocity, $v_{\rm esc}$, calculated using \texttt{MWPotential2014} implemented in the Python package \texttt{galpy} \citep{Bovy2015}. This initial kinematic selection yields 752,319 sources with nominal unbound orbits. 

However, given the uncertainties in astrometric and RV measurements, particularly for distant and faint sources, a substantial fraction of these sources are expected to be contaminants rather than genuinely unbound stars. To obtain a more reliable sample of HVS candidates, we apply a series of quality cuts, largely following the criteria commonly adopted in previous \textit{Gaia} DR3 searches \citep{Marchetti2022,Liao2023}, supplemented by the quality recommendations for \textit{Gaia} DR4 \citep{Hernandez2026,Sartoretti2026}.

For astrometry, we exclude sources flagged as having unreliable astrometric solutions and require renormalized unit weight error (RUWE) $<1.4$, at least 15 visibility periods, an astrometric goodness of fit $<10$, and finite proper motions with positive uncertainties. For RVS measurements, we require finite RVs with uncertainties satisfying $0<\sigma_{\rm RV}<30\,\kms$, an expected RVS signal-to-noise ratio $>5$, and at least ten RV transits. Finally, to ensure relatively reliable parallax-based distance estimates, we require positive zero-point-corrected parallaxes and relative parallax uncertainties of $\sigma_\varpi/\varpi_{\rm corrected}<0.2$. After applying these criteria, 727 HVS candidates remain. The cumulative number of sources retained after each selection criterion is summarized in Table~\ref{tab:cuts}.

\begin{deluxetable}{lr}
\tablecaption{Cumulative sample selection\label{tab:cuts}}
\tablehead{\colhead{Selection criteria} & \colhead{Number of sources}}
\startdata
\textit{Gaia} DR4 sources with RVs & 84,325,724 \\
Positive corrected parallax and finite 6D measurements & 77,984,772 \\
$v_{\rm GC}>v_{\rm esc}$ & 752,319 \\
\texttt{unreliable\_astrometry} = False & 742,322  \\
\texttt{ruwe} $<1.4$ & 693,408 \\
\texttt{visibility\_periods\_used} $\geq15$ & 693,340 \\
\texttt{astrometric\_gof\_al} $<10$ & 682,085 \\
\texttt{radial\_velocity\_error} $<30\,\kms$ & 676,632 \\
\texttt{rv\_expected\_sig\_to\_noise} $>5$ & 44,990 \\
\texttt{rv\_nb\_transits} $\geq10$ & 44,561 \\
$\varpi_{\rm corrected}/\sigma_\varpi>5$ & 727 \\
Visual confirmation of Ca II triplet& 161 \\
\enddata
\end{deluxetable}

\subsection{Visual inspection of RVS spectra}\label{sec:rvs}

To further assess the reliability of the {\it Gaia} DR4 RVs, we retrieve the epoch RVS spectra of all 727 candidates and combine them after excluding contaminated transits. The wavelength range of the \textit{Gaia} RVS covers the prominent Ca II triplet absorption lines, which are among the primary spectral features used for RV measurements. Through visual inspection, we retain 161 sources with clearly identifiable Ca II triplet absorption lines whose Doppler shifts are consistent with the {\it Gaia} DR4 RVs.

\begin{figure}
\centering
\includegraphics[width=.75\textwidth]{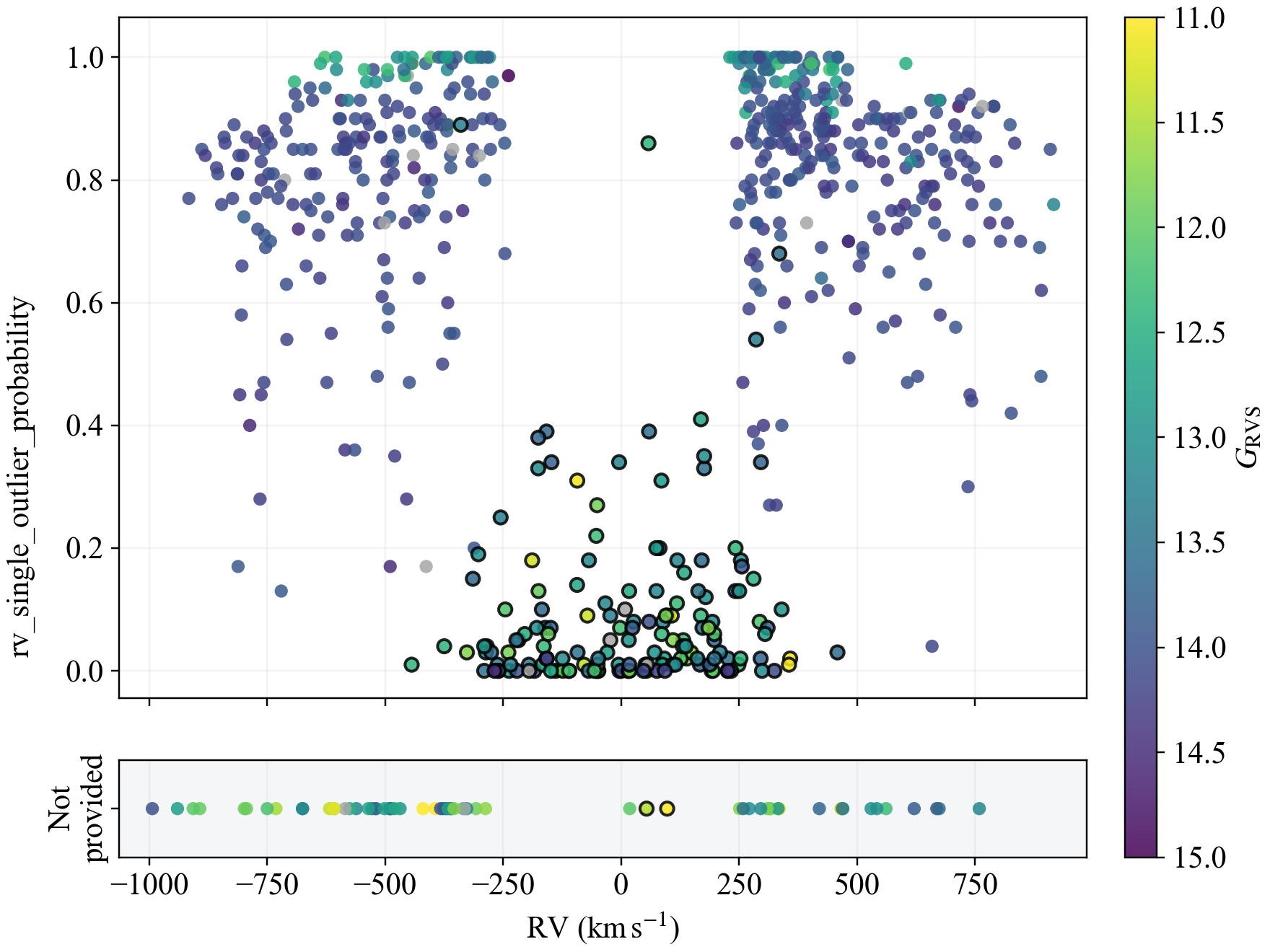}
\caption{Results of the visual inspection of the RVS spectra of the 727 quality-selected HVS candidates. The $x$ and $y$-axes show the {\it Gaia} DR4 RVs and RV outlier probabilities, respectively. The points are color-coded by their $G_{\rm RVS}$ magnitudes (gray for sources without available magnitudes). The 161 sources retained through visual inspection of their RVS spectra are highlighted with black outlines. Sources without available outlier probabilities are shown in the lower panel.}
\label{fig:rv}
\end{figure}

\textit{Gaia} DR4 introduces a new parameter, \texttt{rv\_single\_outlier\_probability}, which estimates the likelihood of an erroneous RV measurement based on the shape of the cross-correlation function using a machine-learning approach. This parameter is adopted by the \textit{Gaia} DR4 pipeline to filter out spurious RVs at the faint end, using a magnitude-dependent threshold \citep{Sartoretti2026}. Fig.~\ref{fig:rv} shows the RV measurements and outlier probabilities of the 727 candidates, with the 161 sources retained through visual inspection highlighted. We find that the retained sources are concentrated in the region with \texttt{rv\_single\_outlier\_probability} $<0.4$ and $|{\rm RV}|<500\,\kms$.

\subsection{Monte Carlo sampling of kinematics}\label{sec:orbit}

As in previous \textit{Gaia} data releases, the formal uncertainties of the astrometric parameters in \textit{Gaia} DR4 are generally underestimated, with typical uncertainty inflation factors ranging from 1.05 to 1.3 \citep{Hernandez2026}. In addition, systematic errors remain in both parallax and proper motion measurements. To account for these effects, we first inflate the formal astrometric uncertainties in \textit{Gaia} DR4 by a factor of 1.2 and then add uncertainty floors of 0.01\,mas for the parallax and 0.01\,mas\,yr$^{-1}$ for each proper motion component in quadrature.

Note that the relative parallax uncertainty cut adopted in our initial sample selection is based on the formal uncertainties provided in the \textit{Gaia} DR4 catalog, without applying the above uncertainty correction. We apply the uncertainty correction only when performing Monte Carlo (MC) sampling to propagate the measurement uncertainties into the derived kinematic and orbital parameters.

For each source, we construct the measurement vector
\begin{equation}
\boldsymbol{q}=(\varpi_{\rm corrected},\mu_{\alpha*},\mu_\delta,v_{\rm RV}),
\end{equation}
and its covariance matrix using the parallax and proper motion correlation coefficients provided in the \textit{Gaia} DR4 catalog, assuming that the RV measurement is independent of the astrometric measurements. The corrected covariance matrix is given by
\begin{equation}
\boldsymbol{\Sigma}_{\rm corrected}=
\boldsymbol{A}\boldsymbol{\Sigma}_{\rm catalog}\boldsymbol{A}^{\rm T}
+\boldsymbol{\Sigma}_{\rm floor},
\label{eq:cov}
\end{equation}
where $\boldsymbol{\Sigma}_{\rm catalog}$ is the covariance matrix constructed from the {\it Gaia} DR4 uncertainties and correlation coefficients, $\boldsymbol{A}=\operatorname{diag}(1.2,1.2,1.2,1)$ is the uncertainty inflation matrix, and $\boldsymbol{\Sigma}_{\rm floor}=\operatorname{diag}(0.01^2,0.01^2,0.01^2,0)$ accounts for additional systematic uncertainty floors, with the appropriate squared units for each astrometric parameter.

We perform 2000 MC realizations for each of the 161 candidates by sampling from the multivariate Gaussian distribution defined by $\boldsymbol{q}$ and $\boldsymbol{\Sigma}_{\rm corrected}$. Realizations with non-positive parallaxes are resampled, and heliocentric distances are estimated by inverting the sampled parallaxes. The sky positions are fixed at their \textit{Gaia} DR4 reference epoch of J2017.5. Throughout this work, unless otherwise specified, we adopt the 50th percentiles of the MC distributions as the estimates of the derived kinematic parameters and the 16th and 84th percentiles as their lower and upper uncertainty bounds, respectively.

\subsection{Orbital integration}

For each MC realization, we integrate the backward orbit with a total time of 100 Myr and a time step of 10 kyr using the Galactic potential model \texttt{MWPotential2014} implemented in \texttt{galpy} \citep{Bovy2015}. We record the position and time of the first Galactic disk-crossing, determined by linear interpolation between successive orbital positions.

We define the probability of a star being gravitationally unbound from the Milky Way, $\punb$, as the fraction of MC realizations in which its total Galactocentric velocity exceeds the escape velocity calculated using \texttt{MWPotential2014}. To identify HVS candidates with a possible GC origin, we define $\pmin$ as the fraction of MC realizations in which the first Galactic disk-crossing occurs within 1 kpc of the GC over the past 100 Myr. 

Finally, by requiring $\pmin>0.2$, we identify 11 HVS candidates with a possible GC origin from the sample of 161 sources. This relatively loose threshold allows for uncertainties in the adopted Galactic potential and solar parameters, as well as possible perturbations to the stellar trajectories in the vicinity of GC. Such uncertainties in the Galactic potential can lead to kpc-scale offsets in the reconstructed disk-crossing positions of HVSs \citep{Boubert2020,Liao2023}.
Among these 11 candidates, we further define a gold sample by requiring a minimum separation of less than 100 pc between the disk-crossing positions and the GC across all MC realizations. This additional criterion yields five candidates whose disk-crossing distributions extend into the immediate vicinity of the GC, making them particularly interesting targets for further investigation.

\section{Results}\label{sec:results}

\subsection{Hypervelocity star candidates}

\begin{figure}
\centering
\includegraphics[width=.8\textwidth]{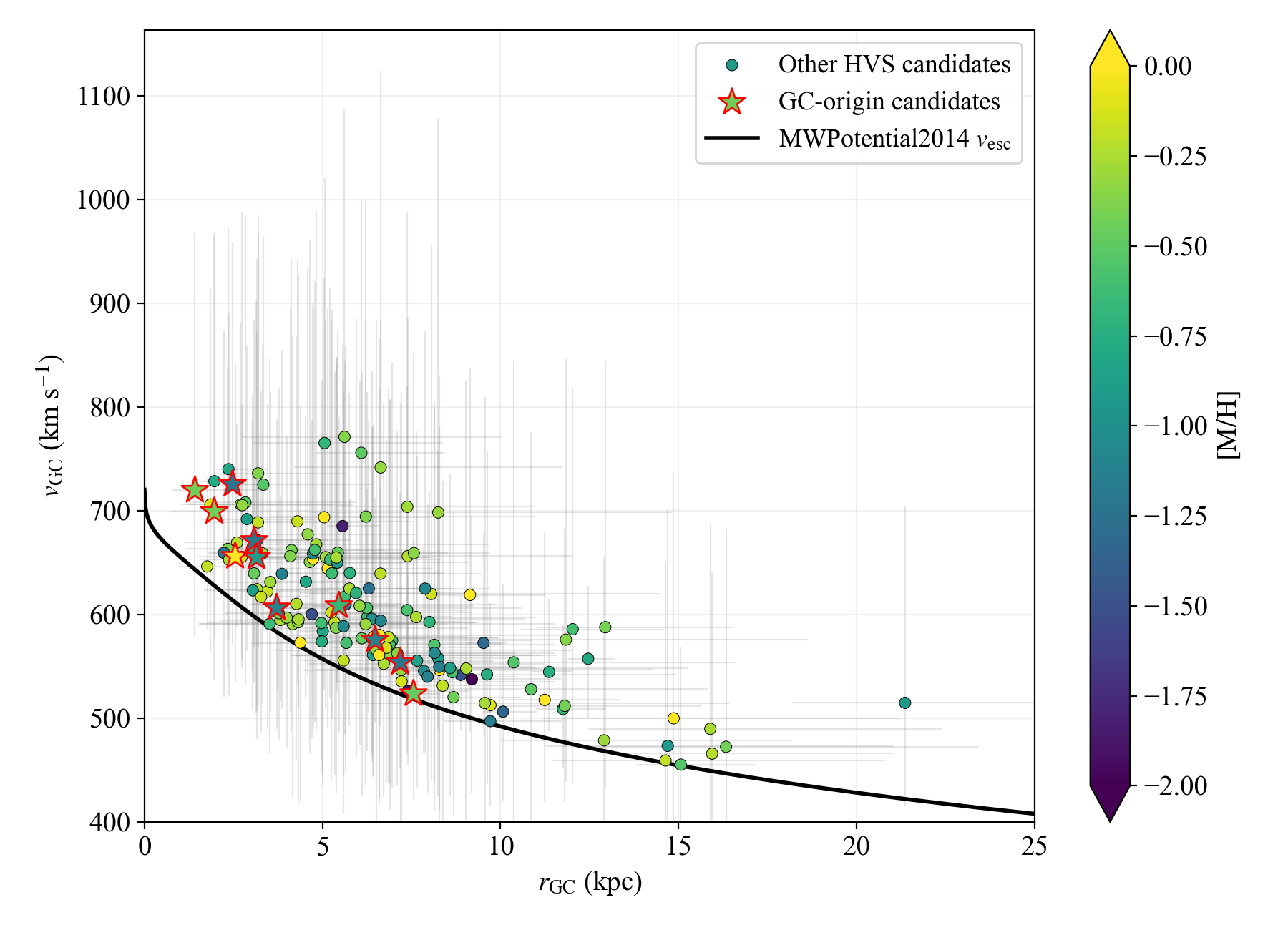}
\caption{Distribution of the 161 HVS candidates in the Galactocentric radius--total velocity plane, color-coded by their metallicities derived from \textit{Gaia} XP spectra. The points and error bars represent the medians and the 16th--84th percentile intervals of the MC realizations, respectively. The black curve represents the escape velocity of the Milky Way using \texttt{MWPotential2014}.}
\label{fig:161}
\end{figure}

Fig.~\ref{fig:161} shows the distribution of the 161 HVS candidates retained after visual inspection of their RVS spectra in the Galactocentric radius--total velocity ($r_{\rm GC}$--$v_{\rm GC}$) plane, with the escape velocity curve calculated using \texttt{MWPotential2014} shown as a reference. All 161 candidates have $\punb>0.5$, and their mean metallicity is $\rm [M/H]=-0.54$. The candidate with the highest Galactocentric velocity is \textit{Gaia} DR4 source ID 4042281347643329664, with $v_{\rm GC}=771.1^{+315.4}_{-206.3}\,\kms$. 

We also investigate possible associations between these HVS candidates and other Galactic substructures by integrating their orbits backward in time. We adopt the catalog of dwarf galaxies from \citet{2018A&A...619A.103F} and the catalog of globular clusters from \citet{Harris2010}. Interestingly, we find that one candidate (source ID 6034091436408414464) passed within 2.5 kpc of the Sagittarius dwarf spheroidal galaxy approximately 30 Myr ago, which will be further investigated in Section~\ref{fig:sgr}.

\subsection{Candidates with a possible GC origin}

\begin{deluxetable*}{rrrrrrrrrrr}
\tabletypesize{\scriptsize}
\tablewidth{0pt}
\tablecaption{\textit{Gaia} DR4 astrometry, photometry, RVs, and metallicities of the 11 HVS candidates with a possible GC origin.\label{tab:measurements}}
\tablehead{
\colhead{\textit{Gaia} DR4 source ID} &
\colhead{$\alpha$} &
\colhead{$\delta$} &
\colhead{$G$} &
\colhead{$\varpi_{\rm corrected}$} &
\colhead{$\mu_{\alpha *}$} &
\colhead{$\mu_{\delta}$} &
\colhead{RV} &
\colhead{$\rm [M/H]$} \\
\colhead{} &
\colhead{(deg)} &
\colhead{(deg)} &
\colhead{(mag)} &
\colhead{(mas)} &
\colhead{(mas\,yr$^{-1}$)} &
\colhead{(mas\,yr$^{-1}$)} &
\colhead{(km\,s$^{-1}$)} &
\colhead{(dex)}
}
\startdata
6024155287270264960 & $248.82333$ & $-33.77976$ & $14.77$ &
$0.1280 \pm 0.0202$ & $-21.885 \pm 0.012$ & $-12.837 \pm 0.009$ &
$-68.7 \pm 3.5$ & $-1.228$ \\
6653171217894923136 & $272.78148$ & $-54.16520$ & $14.78$ &
$0.1195 \pm 0.0166$ & $-0.646 \pm 0.010$ & $-20.233 \pm 0.009$ &
$17.6 \pm 3.1$ & $-1.094$ \\
6709413191858218496 & $278.18555$ & $-45.05033$ & $14.75$ &
$0.1047 \pm 0.0185$ & $5.241 \pm 0.012$ & $-17.394 \pm 0.010$ &
$24.2 \pm 3.1$ & $-0.902$ \\
4542240112400847488 & $260.43406$ & $13.16638$ & $15.18$ &
$0.1063 \pm 0.0194$ & $-5.444 \pm 0.009$ & $8.837 \pm 0.010$ &
$0.5 \pm 3.2$ & $-1.107$ \\
6163826970877688320 & $206.54695$ & $-36.24749$ & $14.53$ &
$0.1147 \pm 0.0163$ & $-16.641 \pm 0.009$ & $-1.568 \pm 0.009$ &
$296.5 \pm 2.7$ & $-1.219$ \\
4112051888769612032 & $256.43604$ & $-25.67417$ & $14.47$ &
$0.0978 \pm 0.0152$ & $-15.452 \pm 0.010$ & $0.667 \pm 0.008$ &
$53.8 \pm 1.7$ & $+0.020$ \\
4068339807724234240 & $266.04363$ & $-24.11467$ & $14.88$ &
$0.1128 \pm 0.0199$ & $-19.806 \pm 0.013$ & $-3.939 \pm 0.011$ &
$91.6 \pm 2.8$ & $-0.439$ \\
5956160629226084864 & $269.99066$ & $-43.92955$ & $14.42$ &
$0.0987 \pm 0.0138$ & $-0.376 \pm 0.009$ & $-18.222 \pm 0.008$ &
$81.7 \pm 2.5$ & $-1.219$ \\
4061412957406632576 & $262.43284$ & $-27.68190$ & $14.64$ &
$0.1005 \pm 0.0195$ & $-16.131 \pm 0.016$ & $-9.498 \pm 0.013$ &
$-166.4 \pm 1.6$ & $-0.442$ \\
6633387151117727744 & $285.62893$ & $-59.40029$ & $14.45$ &
$0.1014 \pm 0.0146$ & $4.537 \pm 0.007$ & $-15.665 \pm 0.006$ &
$163.8 \pm 2.1$ & $-0.667$ \\
6078516310363585792 & $191.92947$ & $-51.09868$ & $14.96$ &
$0.1394 \pm 0.0201$ & $-19.328 \pm 0.009$ & $-0.646 \pm 0.010$ &
$256.0 \pm 2.7$ & $-0.483$ \\
\enddata
\tablecomments{Complete table for 161 HVS candidates is provided online. $G$ is the mean magnitude from {\it Gaia} DR4, without extinction correction.
Parallaxes are corrected for the zero point. All the quoted measurement uncertainties are the original uncertainties from {\it Gaia} DR4.}
\end{deluxetable*}

\begin{deluxetable*}{rrrrrc}
\tabletypesize{\scriptsize}
\tablewidth{0pt}
\tablecaption{Galactocentric kinematics and first disk-crossing diagnostics
of the 11 candidates with a possible GC origin.\label{tab:kinematics}}
\tablehead{
\colhead{\textit{Gaia} DR4 source ID} &
\colhead{$v_{\rm GC}$} &
\colhead{$r_{\rm GC}$} &
\colhead{$P_{\rm unb}$} &
\colhead{$P_{1\,\rm kpc}$} &
\colhead{$R_{\min,\,\rm MC}$} \\
\colhead{} &
\colhead{($\kms$)} &
\colhead{(kpc)} &
\colhead{} &
\colhead{} &
\colhead{(pc)}
}
\startdata
6024155287270264960 &
$725.5^{+234.0}_{-154.8}$ & $2.47^{+0.71}_{-0.23}$ &
$0.750$ & $0.418$ & $550$ \\
6653171217894923136 &
$606.4^{+182.5}_{-117.1}$ & $3.71^{+0.87}_{-0.15}$ &
$0.562$ & $0.372$ & $14$ \\
6709413191858218496 &
$655.0^{+247.0}_{-149.7}$ & $3.15^{+2.19}_{-0.49}$ &
$0.613$ & $0.326$ & $87$ \\
4542240112400847488 &
$575.5^{+136.6}_{-80.6}$ & $6.48^{+1.95}_{-0.73}$ &
$0.656$ & $0.322$ & $236$ \\
6163826970877688320 &
$553.7^{+163.5}_{-102.4}$ & $7.18^{+1.25}_{-0.56}$ &
$0.585$ & $0.303$ & $80$ \\
4112051888769612032 &
$656.0^{+185.2}_{-121.5}$ & $2.55^{+2.43}_{-1.07}$ &
$0.593$ & $0.279$ & $83$ \\
4068339807724234240 &
$719.6^{+248.8}_{-142.1}$ & $1.42^{+2.03}_{-0.63}$ &
$0.635$ & $0.278$ & $755$ \\
5956160629226084864 &
$671.2^{+212.9}_{-137.9}$ & $3.08^{+2.09}_{-0.82}$ &
$0.658$ & $0.263$ & $76$ \\
4061412957406632576 &
$699.2^{+268.5}_{-162.6}$ & $1.96^{+3.00}_{-1.24}$ &
$0.618$ & $0.241$ & $458$ \\
6633387151117727744 &
$608.4^{+181.7}_{-122.9}$ & $5.46^{+1.66}_{-0.75}$ &
$0.634$ & $0.225$ & $333$ \\
6078516310363585792 &
$523.5^{+148.8}_{-101.5}$ & $7.55^{+0.76}_{-0.35}$ &
$0.518$ & $0.208$ & $159$ \\
\enddata
\tablecomments{
The quoted $v_{\rm GC}$ and $r_{\rm GC}$ values are the medians of the MC distributions, with uncertainties defined by the 16th and 84th percentiles.
All MC realizations include the adopted astrometric uncertainty corrections. $P_{\rm unb}$ is the fraction of MC realizations with $v_{\rm GC}>v_{\rm esc}(r_{\rm GC})$, using the escape velocity of \texttt{MWPotential2014}.
$P_{1\,\rm kpc}$ is the fraction of all MC realizations whose first backward disk-crossing occurs within $1\,\kpc$ of the GC over the past 100\,Myr.
$R_{\min,\,\rm MC}$ is the minimum distance between the
MC-sampled first disk-crossing positions and the GC.}
\end{deluxetable*}

\begin{figure*}
\centering
\includegraphics[width=\textwidth]{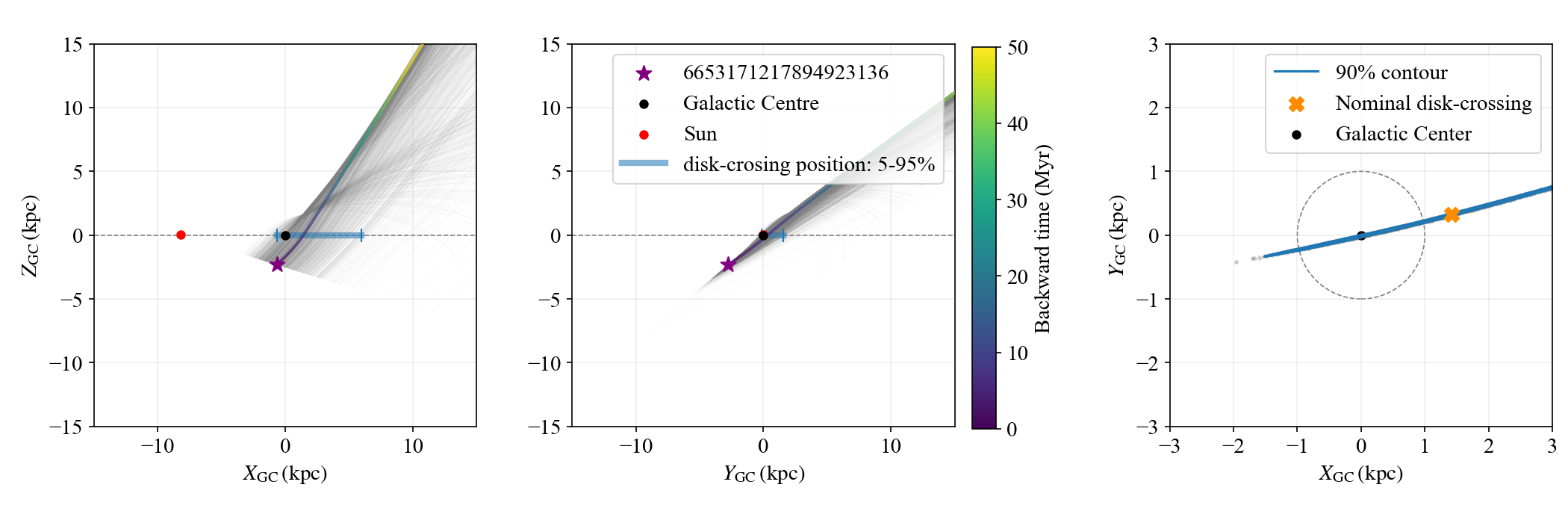}
\includegraphics[width=\textwidth]{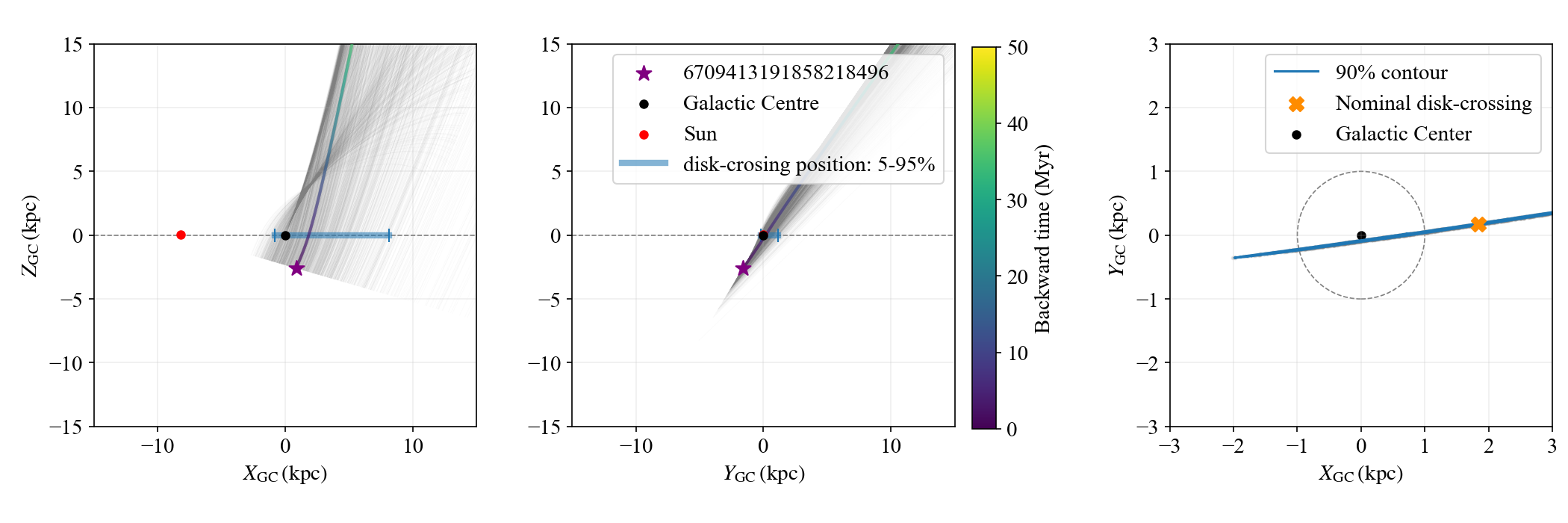}
\includegraphics[width=\textwidth]{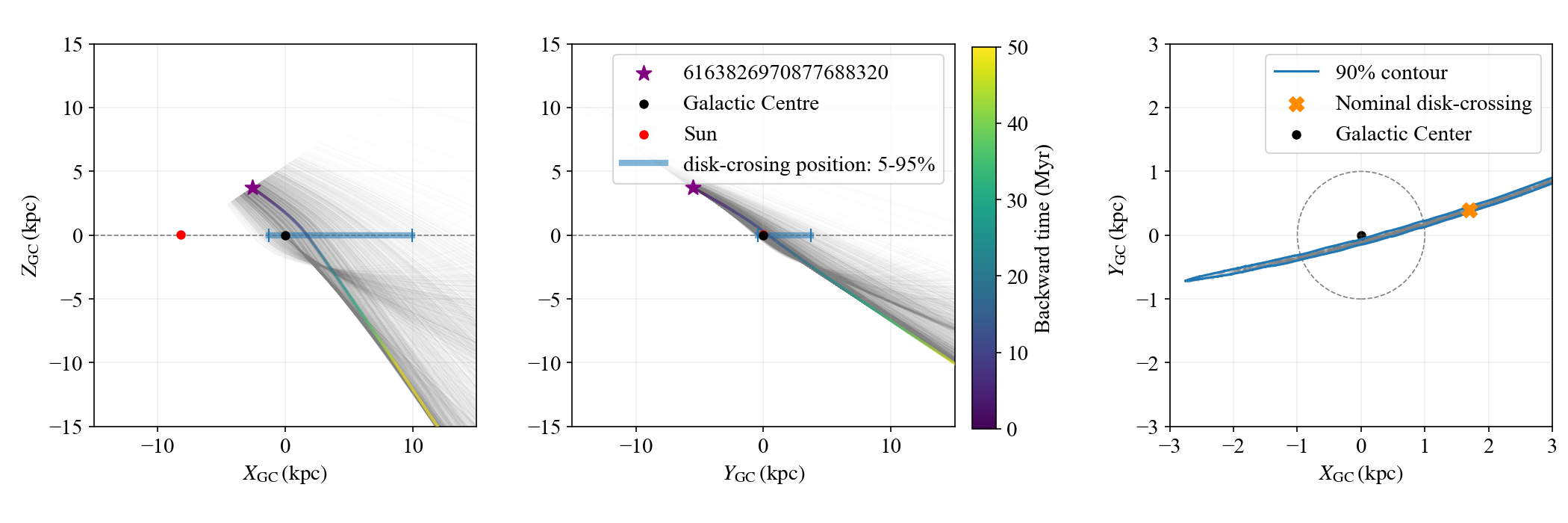}
\caption{
Reconstructed orbits and first Galactic disk-crossing distributions
of the HVS candidates in the gold sample.
The left and middle panels show the backward-integrated orbits
in the $X_{\rm GC}$--$Z_{\rm GC}$ and $Y_{\rm GC}$--$Z_{\rm GC}$ planes,
respectively, color-coded by lookback time.
The star symbols indicate the present-day positions of the candidates,
while the red and black dots mark the positions of the Sun and the GC,
respectively. The gray curves represent the orbits obtained from
the MC realizations.
The right panels show the distributions of the first Galactic disk-crossing
positions, with gray dots representing individual MC realizations
and blue contours enclosing 90\% of the probability estimated
using kernel density estimation (KDE).
The yellow crosses indicate the disk-crossing positions of the nominal orbits.
All candidates in the gold sample have MC realizations
with disk-crossing positions within 100\,pc of the GC.
}
\label{fig:orbit}
\end{figure*}

\begin{figure*}
\centering
\includegraphics[width=\textwidth]{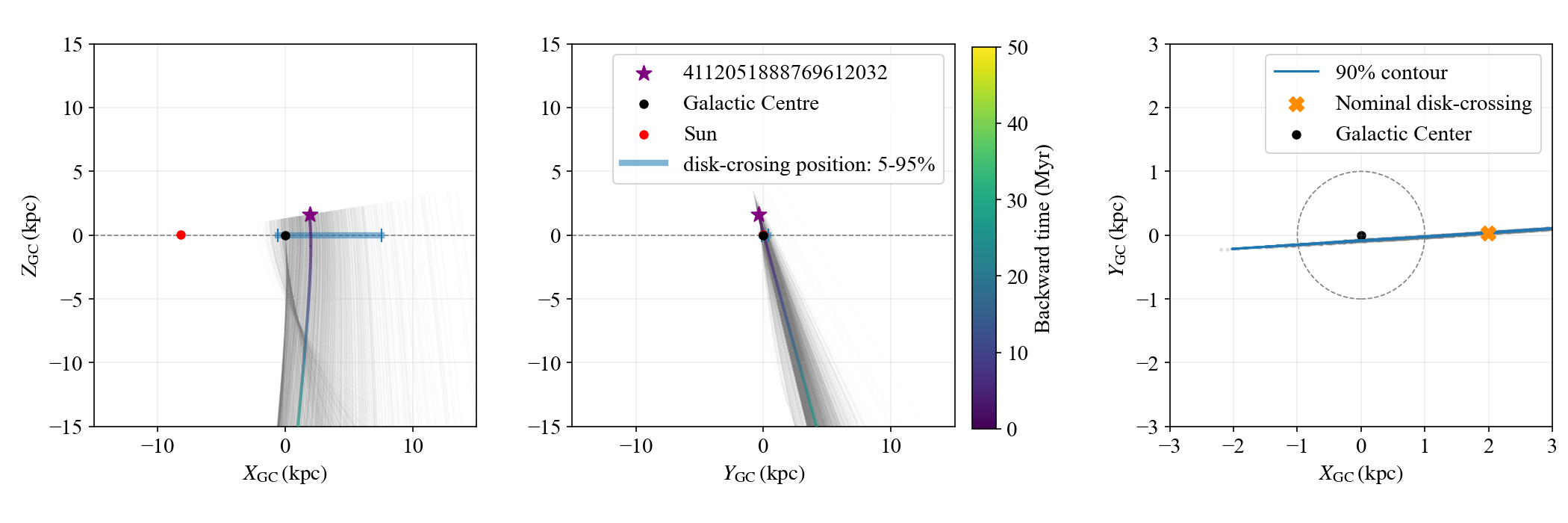}
\includegraphics[width=\textwidth]{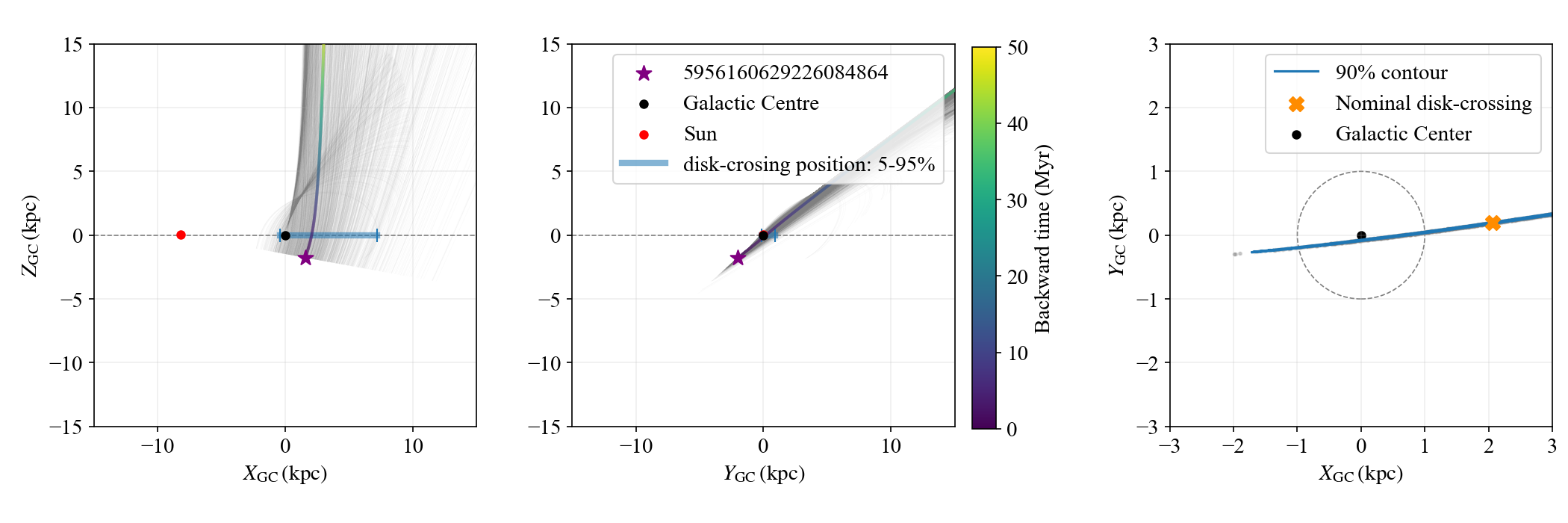}
\caption{Similar to Fig.~\ref{fig:orbit}, but for two additional stars in the gold sample.
}
\label{fig:orbit2}
\end{figure*}

The 11 HVS candidates with a possible GC origin ($\pmin>0.2$) are highlighted by red star symbols in Fig.~\ref{fig:161}, and their properties are listed in Tables~\ref{tab:measurements} and \ref{tab:kinematics}. %These candidates exhibit a spatial concentration toward the GC, in agreement with the predicted spatial distribution of GC-ejected HVSs detectable in \textit{Gaia} DR4 \citep{Evans2022b}.
Among these candidates, five have MC-sampled disk-crossing positions reaching within 100 pc of the GC. Figs.~\ref{fig:orbit} and \ref{fig:orbit2} show their reconstructed orbits and the probability distributions of their first Galactic disk-crossing positions. The disk-crossing contours extend to the immediate vicinity of the GC, making these five candidates particularly promising GC-ejected stars. We therefore define them as our gold sample.

Although all 11 candidates have $\punb>0.5$, their inferred velocities are subject to observational uncertainties, and gravitationally bound orbits are still possible. For ten of the 11 candidates, we find that the MC realization yielding the closest disk-crossing position to the GC corresponds to a gravitationally bound orbit. The only exception is \textit{Gaia} DR4 source ID 6024155287270264960, which has a Galactocentric velocity of $725.5^{+234.0}_{-154.8}\,\kms$ and a velocity of $660.4\,\kms$ in the MC realization with the closest disk-crossing to the GC.
Nevertheless, these bound orbital solutions still correspond to
high velocities, with $v_{\rm GC}\sim v_{\rm esc}-100\,\kms$.
Theoretical studies have long predicted that a substantial fraction of stars ejected through the Hills mechanism do not acquire sufficient velocities to escape the Galactic gravitational potential and instead follow highly eccentric bound orbits \citep{Bromley2006,Kenyon2008,Marchetti2018}. Such bound GC-ejected stars, like their unbound counterparts, can also serve as valuable probes of the stellar environment in the GC. Recent studies have also identified gravitationally bound high-velocity stars with possible GC origins (\citealp{Cavieres2026a,Cavieres2026b}; Chen et al., in prep.).

Metallicity provides an additional diagnostic for distinguishing bound GC-ejected stars from other stellar halo populations. Among the 11 candidates with a GC origin, four have metallicities of $\rm [M/H]>-0.5$. Their relatively high metallicities disfavor an association with metal-poor halo populations, particularly Gaia--Enceladus--Sausage (GES). We'll further discuss the metallicities of our GC-ejected candidates in Section~\ref{sec:metal}.

\section{Discussion}\label{sec:discussion}

\subsection{Refining the distances}

Given the small parallaxes ($\varpi\sim0.1$ mas) for the candidates,
their inferred distances and tangential velocities are sensitive
to astrometric uncertainties. We further investigate their distances
through isochrone fitting and examine the reliability of their
parallaxes using \textit{Gaia} DR4 epoch astrometry.

\subsubsection{Star-pair reddening estimation}\label{sec:dust}

Several of our candidates are located at low Galactic latitudes, and some even lie in close physical proximity to the GC, with two sources (4068339807724234240 and 4061412957406632576) having Galactocentric distances of less than $2\,\kpc$. The substantial interstellar extinction and complex spatial distribution of dust in these regions may limit the reliability of reddening estimates from two-dimensional dust maps. We therefore adopt the star-pair method \citep{2013MNRAS.430.2188Y,Zhang2023} to estimate the reddening of each candidate, using stellar atmospheric parameters derived from \textit{Gaia} XP spectra for both the candidates and reference stars. For each candidate, we select reference stars from a low-reddening sample following \citet{Zhang2023}, requiring their atmospheric parameters to satisfy the following similarity criteria:
\begin{align}
|\Delta T_{\rm eff}| &< 30+[0.005(6000-T_{\rm eff})]^2\ \mathrm{K},\\
|\Delta\log g| &< 0.5\ \mathrm{dex},\\
|\Delta[\mathrm{M/H}]| &< 0.3\ \mathrm{dex}.
\end{align}
The intrinsic colors of each candidate are estimated by fitting the colors of its reference stars as linear functions of $T_{\rm eff}$, $\log g$, and $\mathrm{[M/H]}$.
We infer $\ebv$ from the color excesses in
$G_{\rm BP}-G$ and $G-G_{\rm RP}$ using the temperature- and reddening-dependent extinction coefficients of \citet{Zhang2023},
accounting for the covariance between the two colors.
We adopt a systematic uncertainty of 0.3
for each extinction coefficient.

\begin{figure}
\centering
\includegraphics[width=0.6\columnwidth]{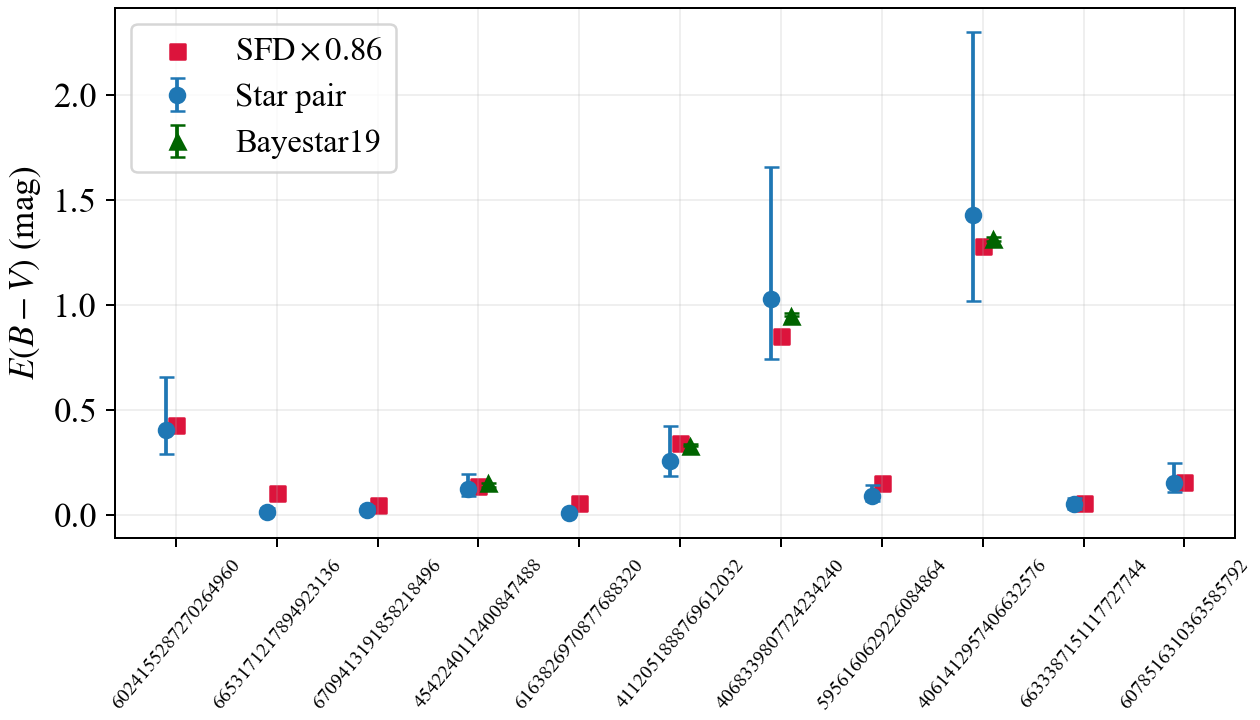}
\caption{
Comparison of the reddening estimates for the 11 HVS candidates
with a possible GC origin obtained using the star-pair method,
the SFD two-dimensional dust map \citep{Schlegel1998},
and the Bayestar three-dimensional dust map \citep{Green2019}.
The Bayestar estimates are shown only where available.
}
\label{fig:extinction}
\end{figure}

Fig.~\ref{fig:extinction} compares the reddening estimates for the 11 HVS candidates with a possible GC origin obtained using the star-pair method, the SFD two-dimensional dust map \citep{Schlegel1998} with a 14\% downward correction \citep{2013MNRAS.430.2188Y}, and the Bayestar three-dimensional dust map \citep{Green2019}, where available.
The reddening estimates obtained from the three methods are generally consistent. Given that the star-pair method provides independent reddening estimates for individual stars without relying on dust maps, we adopt star-pair $\ebv$ estimates in our subsequent analysis.

%Using stars with both XP and APOGEE DR17 atmospheric parameters\citep{Abdurro'uf2022}, we further examine the systematic uncertainties associated with the XP-based reddening estimates. For validation stars with properties similar to S2 and S4, the XP-based estimates are systematically lower by approximately 0.016 and 0.008 mag, respectively. However, the limited validation coverage for the remaining candidates prevents us from applying a reliable systematic correction.

\subsubsection{Isochrone fitting}\label{sec:iso}

\begin{figure}
\centering
\includegraphics[width=\columnwidth]{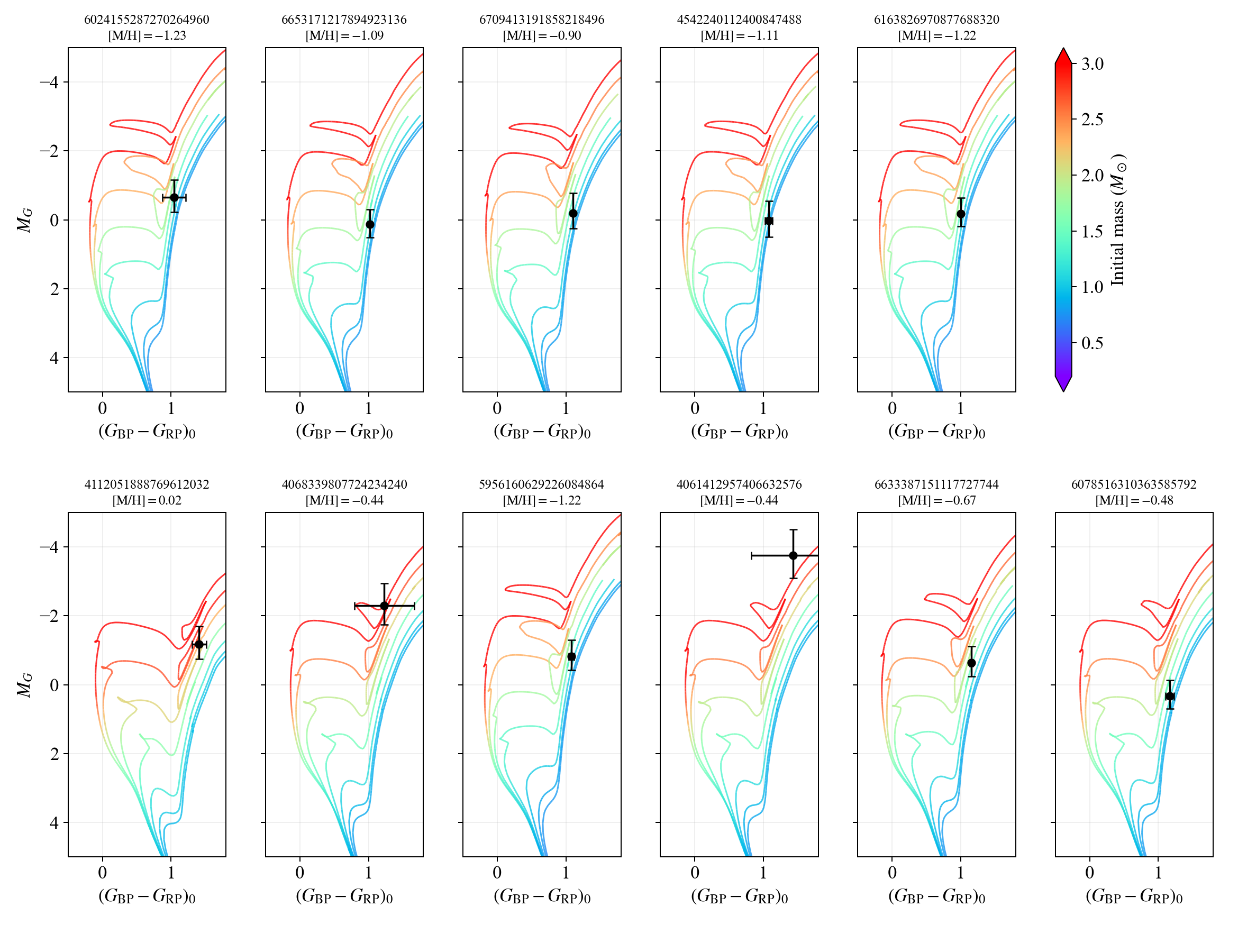}
\caption{
Extinction-corrected CMD of the 11 HVS candidates with
a possible GC origin, constructed using distances inferred
from the {\it Gaia} DR4 parallaxes with zero-point corrections and the median reddening
estimates obtained from the star-pair method.
The PARSEC isochrones correspond to ages of 0.25, 0.5, 1.0,
2.0, 5.0, 10.0, and 13.75\,Gyr, from left to right.
}
\label{fig:cmd}
\end{figure}

We adopt PARSEC v1.2S--COLIBRI isochrones
\citep{2012MNRAS.427..127B,2017ApJ...835...77M}
with \textit{Gaia} DR4 passbands.
The isochrone grid covers metallicities from $-2.2$ to $+0.5$ in steps of 0.1 dex and ages from 0.25 to 13.75 Gyr
in steps of 0.125 Gyr.
Fig.~\ref{fig:cmd} shows the positions of the 11 candidates
on the extinction-corrected color–magnitude diagram (CMD), using distances inferred
from the {\it Gaia} DR4 parallaxes with zero-point corrections and the median reddening
estimates obtained from the star-pair method.
Comparison with isochrones of different ages provides
a preliminary assessment of whether the candidates are
consistent with young or old stellar populations.

We then perform isochrone fitting using the $G$, $G_{\rm BP}$,
and $G_{\rm RP}$ magnitudes together with the corrected parallax,
adopting the median reddening estimated in Section~\ref{sec:dust}.
We assume uniform priors on distance and age, a Salpeter initial mass function, and a Gaussian metallicity prior centered on the XP-inferred metallicity with a standard deviation of 0.2 dex.

\begin{figure*}
\centering
\includegraphics[width=\textwidth]{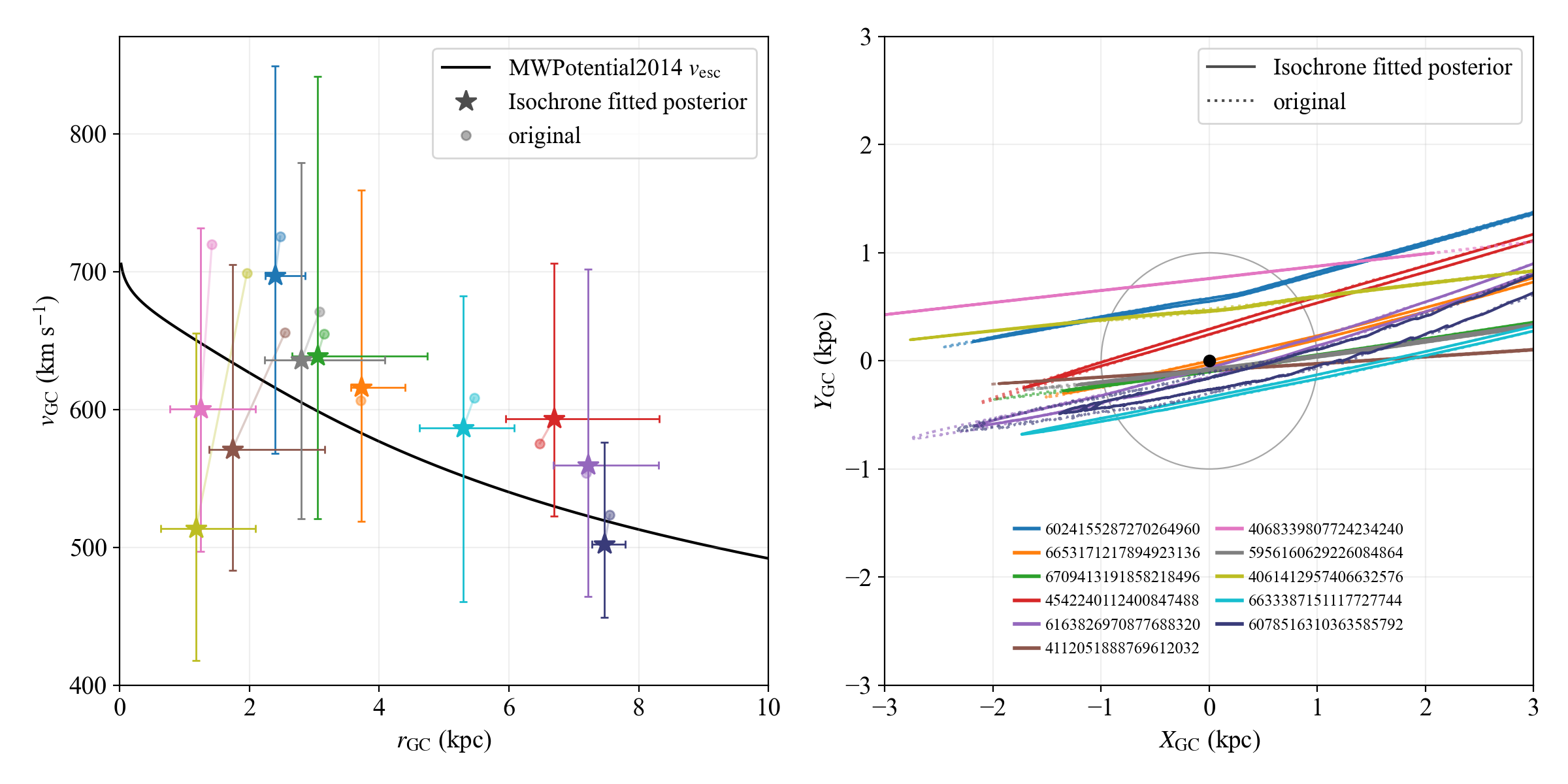}
\caption{
Comparison of the kinematic and orbital properties of the
11 HVS candidates before and after isochrone fitting.
The left panel shows their distributions in the $r_{\rm GC}$--$v_{\rm GC}$ diagram, with the Galactic escape velocity
curve shown for reference.
The right panel shows the 90\% probability contours of
their first Galactic disk-crossing positions.
}
\label{fig:crossings_iso}
\end{figure*}

Using the distance posterior distributions obtained from
isochrone fitting, we recalculate the Galactocentric velocities
and reconstruct the orbits of the candidates, accounting for
the covariance between parallax and proper motions.
Fig.~\ref{fig:crossings_iso} compares their distributions
in the $r_{\rm GC}$--$v_{\rm GC}$ diagram and the 90\% probability
contours of their first Galactic disk-crossing positions
before and after isochrone fitting.
Although four candidates are no longer classified as
gravitationally unbound after incorporating the photometric
constraints, the reconstructed orbits of all the candidates
remain consistent with a possible GC origin.

\subsubsection{Epoch astrometry}\label{sec:epoch}

\begin{figure*}
\centering
\includegraphics[width=\textwidth]{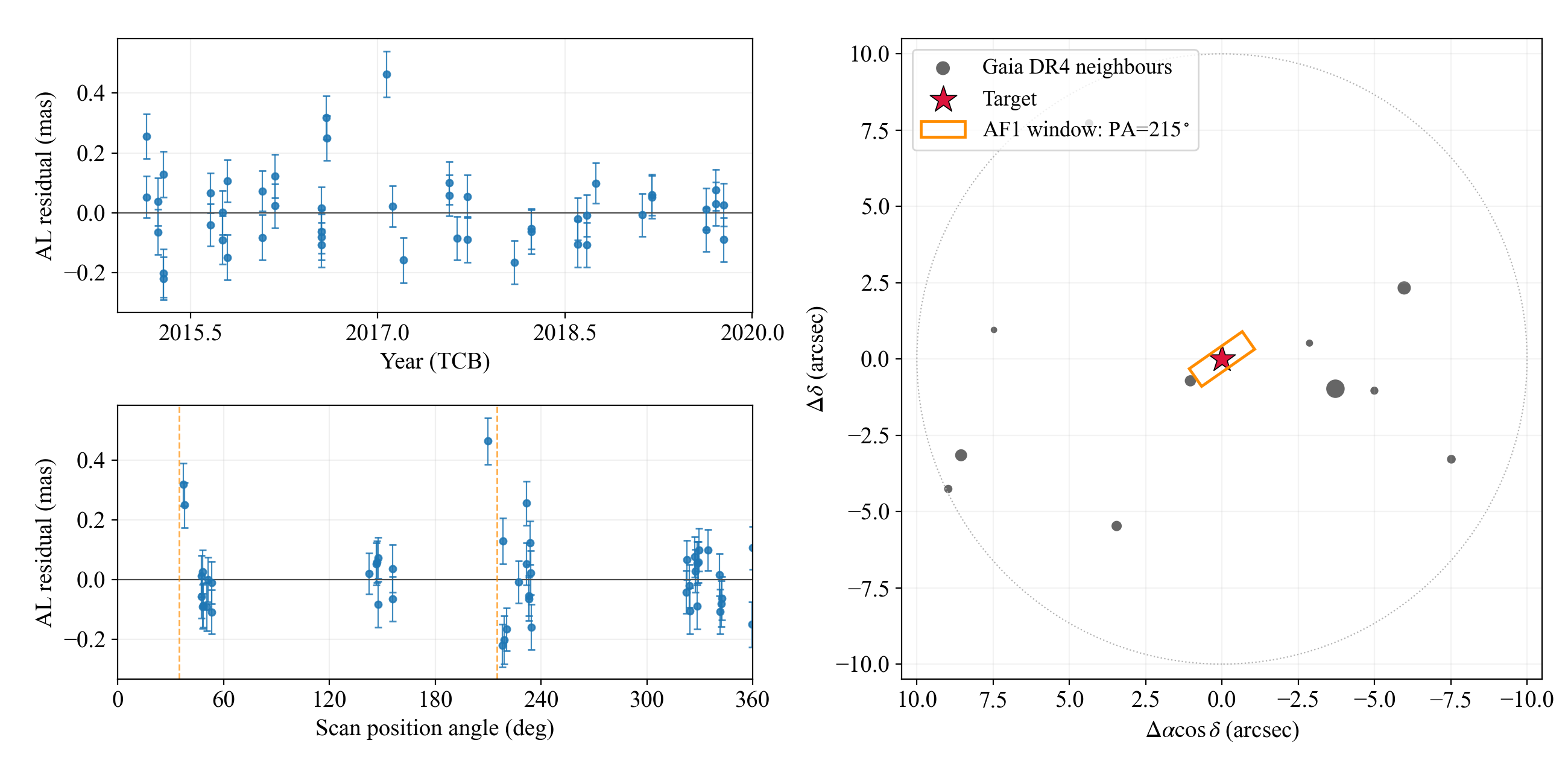}
\caption{
An example of potential astrometric contamination from
a nearby source.
The left and middle panels show the AL residuals
as functions of observation time and scan position angle,
respectively.
The right panel shows the spatial distribution of neighboring
\textit{Gaia} sources within $10\arcsec$ of the candidate,
with brighter sources represented by larger symbols.
The astrometric window corresponding to a scan position angle
of $215^\circ$ ($35^\circ$) is overlaid.
At this orientation, the window passes close to the nearest
neighboring source, coinciding with the scan position angles
at which large AL residuals are observed.
}
\label{fig:epoch}
\end{figure*}

Half of our candidates are located within $20^\circ$ of the GC in projection, where stellar crowding may affect the reliability of their astrometric measurements. Taking advantage of the newly available \textit{Gaia} DR4 epoch astrometry \citep{Hernandez2026}, we reconstruct the astrometric solutions of our candidates using the individual along-scan (AL) measurements. We examine the AL residuals as functions of observation time and scan position angle to investigate potential astrometric contamination from nearby sources.

Fig.~\ref{fig:epoch} illustrates an example of a candidate (source ID 6024155287270264960) with a close neighbor. The left and middle panels show the AL residuals as functions of observation time and scan position angle, respectively,
while the right panel shows the distribution of neighboring \textit{Gaia} sources within $10\arcsec$ of the candidate. Interestingly, large AL residuals occur at scan position angles around $215^\circ$, where the astrometric window passes close to the nearest neighboring source. This suggests that contamination from nearby sources may contribute to the large AL residuals and potentially bias the astrometric solution. 
After excluding transits with large AL residuals and refitting the astrometry, the corrected parallax increases from 0.128 to 0.180\,mas, with neglectable change in the proper motions. Consequently, the inferred distance decreases from $7.78^{+1.98}_{-1.32}$ to $5.52^{+1.00}_{-0.71}$\,kpc and the Galactocentric velocity from $725.5^{+234.0}_{-154.8}$ to $462.7^{+114.6}_{-81.4}\,\kms$, favoring a gravitationally bound orbit.

\begin{figure*}
\centering
\includegraphics[width=\textwidth]{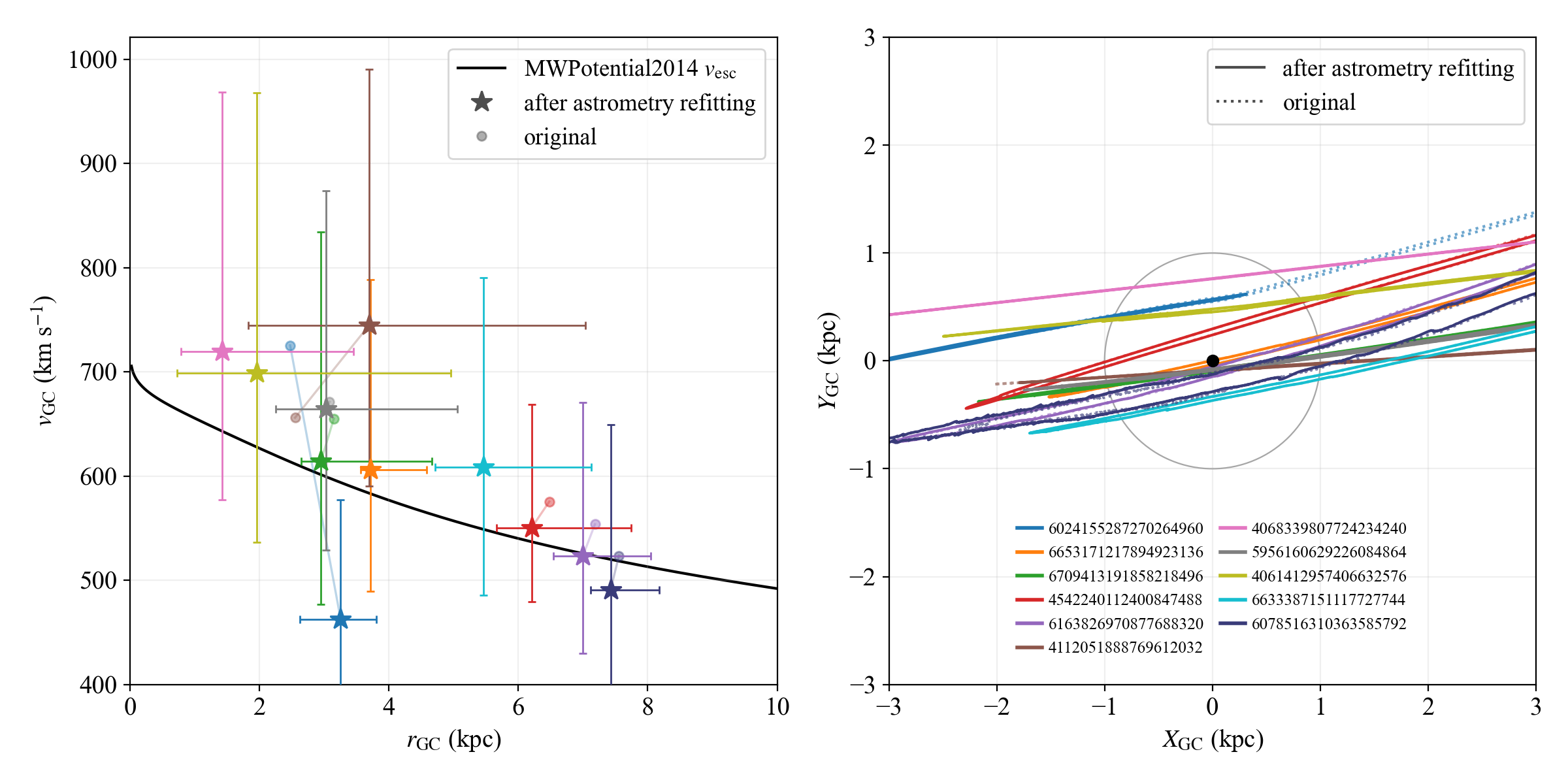}
\caption{
Comparison of the kinematic and orbital properties of the
HVS candidates before and after astrometric refitting.
The left panel shows their distributions in the
$r_{\rm GC}$--$v_{\rm GC}$ diagram, with the Galactic
escape velocity curve shown for comparison.
The right panel shows the 90\% probability contours
of their first Galactic disk-crossing positions.
The updated astrometric solutions are obtained by excluding
transits with absolute weighted mean AL residuals greater
than 0.2\,mas for candidates with neighboring sources
within $2\arcsec$.
}
\label{fig:crossings_epoch}
\end{figure*}

Therefore, for candidates with neighboring sources within $2\arcsec$, we repeat the astrometric fitting after excluding transits for which the absolute value of the weighted mean AL residual exceeds 0.2\,mas. We then apply the parallax zero-point correction to the
refitted parallaxes and repeat our kinematic and orbital analyses using the updated astrometric solutions. Fig.~\ref{fig:crossings_epoch} compares the distributions of the candidates in the $r_{\rm GC}$--$v_{\rm GC}$ diagram and the 90\% probability contours of their first Galactic disk-crossing positions before and after the astrometric refitting. For a small fraction of the candidates, the inferred distances change significantly after astrometric refitting, resulting in a change in their classification from gravitationally unbound to bound. Nevertheless, the reconstructed orbits of the 11 candidates remain consistent with a possible GC origin.

We note that this procedure serves as a sensitivity test for potential astrometric contamination, rather than a definitive correction to the catalog astrometry.

\subsection{Metallicities of GC-ejected HVS candidates}\label{sec:metal}

The metallicities of GC-ejected stars are of particular interest, as their chemical abundance patterns offer a unique opportunity to probe the stellar populations in the heavily obscured central region of the Milky Way. Moreover, metallicity provides an important diagnostic for distinguishing GC-ejected stars that remain gravitationally bound to the Galaxy from halo interlopers on highly radial orbits.

To better constrain the metallicities of our candidates, 
we compare three sets of metallicity estimates:

\begin{enumerate}
    \item The catalogued $[\mathrm{M/H}]$ from \textit{Gaia} DR4, provided by the GSP-Phot module, which jointly fits XP spectra, parallaxes, and apparent $G$-band magnitudes using synthetic stellar spectra and stellar evolutionary models 
    \citep{Creevey2026}.

    \item The $[\mathrm{Fe/H}]$ estimates derived from 
    \textit{Gaia} XP spectra using SpecCLIP (Gu et al., in prep.). SpecCLIP adopts a data-driven approach that aligns the latent representations of \textit{Gaia} XP and LAMOST low-resolution 
    spectra \citep{Cui2012} through contrastive learning and infers stellar parameters and chemical abundances through supervised fine-tuning \citep{Zhao2025}.

    \item The $[\mathrm{Fe/H}]$ estimates derived from the Ca\,\textsc{ii} triplet (CaT) in \textit{Gaia} RVS spectra (Li et al., in prep.). The absorption lines are fitted with Voigt profiles, and their summed equivalent widths are converted into $[\mathrm{Fe/H}]$ using an empirical calibration 
    that accounts for the luminosity dependence of the CaT strengths \citep{Carrera2013,LiXY2025}. %Given the relatively low signal-to-noise ratios (S/N $\sim 5$--$10$) of the RVS spectra, these metallicities should be regarded as approximate estimates.
\end{enumerate}

\begin{figure}[t]
    \centering
    \includegraphics[width=0.8\columnwidth]{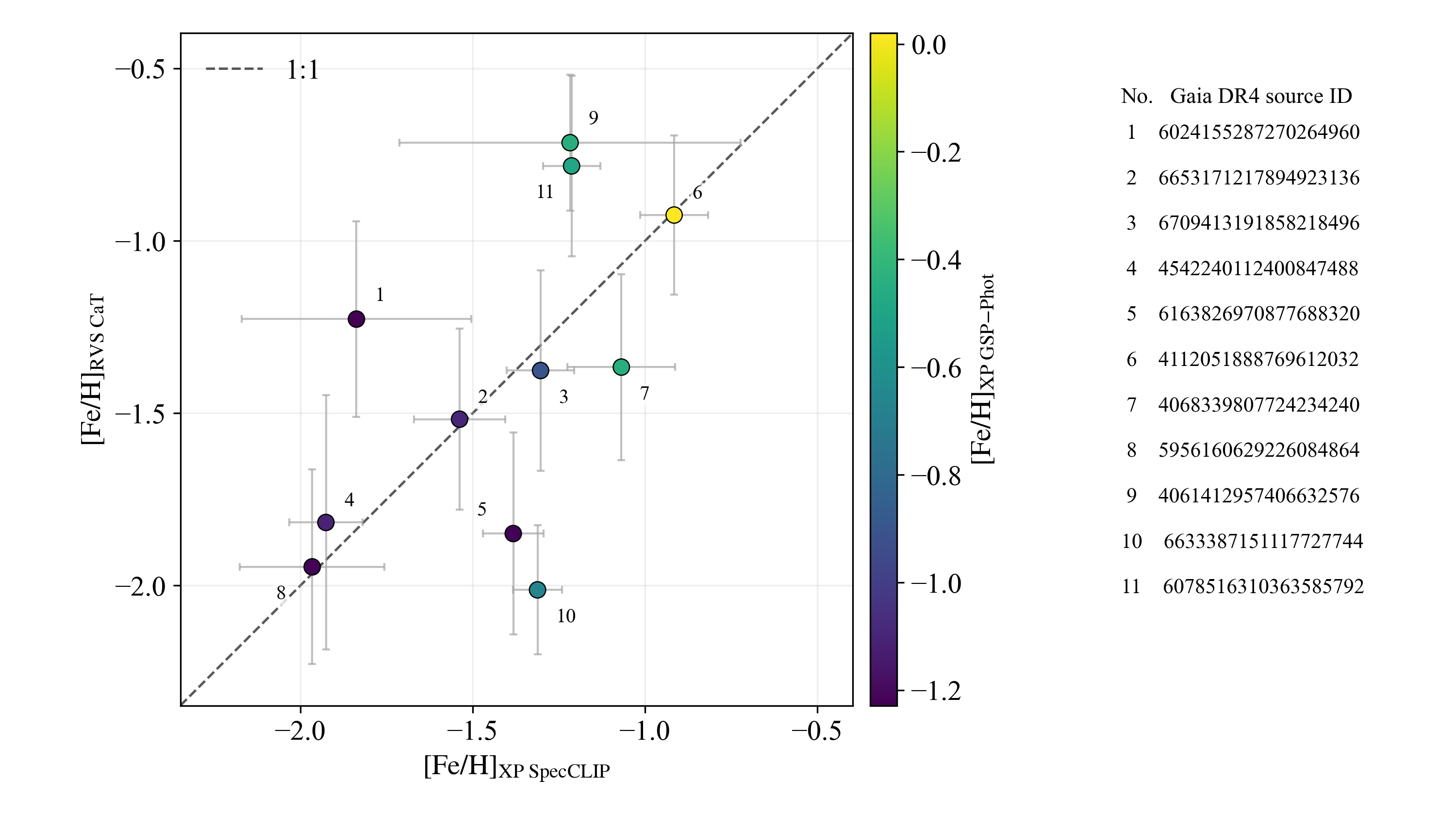}
    \caption{
    Comparison of the $[\mathrm{Fe/H}]$ estimates derived from \textit{Gaia} XP spectra using SpecCLIP and those derived from the Ca\,\textsc{ii} triplet in \textit{Gaia} RVS spectra for our 11 GC-ejected candidates.The symbols are color-coded by the catalogued $[\mathrm{M/H}]$ from \textit{Gaia} DR4.
    The black dashed line indicates the one-to-one relation.}
\label{fig:metallicity_comparison}
\end{figure}

As shown in Fig.~\ref{fig:metallicity_comparison}, the SpecCLIP and CaT-based metallicities are broadly consistent with each other, with a negligible median offset and a standard deviation of $0.40$ dex in their differences. Both methods yield relatively low iron abundances of $[\mathrm{Fe/H}]<-0.5$ for all 11 candidates. To compare these estimates with the catalogued $[\mathrm{M/H}]$, we adopt the relation from \citet{Salaris1993}:
\begin{equation}
    [\mathrm{M/H}]=[\mathrm{Fe/H}]
    +\log_{10}\left(
    0.638\times10^{[\alpha/\mathrm{Fe}]}+0.362
    \right).
\end{equation}
Even assuming a relatively high $\alpha$-enhancement of
$[\alpha/\mathrm{Fe}]=+0.4$, the inferred global metallicities remain below $[\mathrm{M/H}]\simeq-0.42$ and are, on average, $0.32$ dex lower than the catalogued GSP-Phot metallicities.

Although the distances inferred from the \textit{Gaia} DR4 parallaxes suggest that all 11 candidates are gravitationally unbound from the Galaxy, we also consider the possibility that they are bound if their distances have been overestimated. Under this alternative scenario, the relatively low metallicities 
of our candidates complicate the distinction between genuine GC-ejected stars and halo interlopers, as metal-poor bound GC-ejected stars may overlap in chemo-dynamical space with GES stars and other halo stars on highly radial orbits \citep{Helmi2018,Belokurov2018,Verberne2025}. High-resolution spectroscopic follow-up to obtain detailed 
elemental abundances would help further constrain their origins.

\subsection{Revisiting GC-ejected HVS candidates from \textit{Gaia} DR3}\label{sec:dr3revisit}

The longer observational baseline of \textit{Gaia} DR4 provides an opportunity to reassess HVS candidates previously identified using DR3. We revisit five candidates with a possible GC origin based on \textit{Gaia} DR3 by \citet{Marchetti2022}, \citet{Liao2023}, and \citet{Deng2026}, comparing their astrometric and RV measurements, inferred Galactocentric velocities, and reconstructed orbits between DR3 and DR4, as well as examining their metallicities.

For source 6016819861087891456 \citep{Liao2023}, the RV remains nearly unchanged, while the corrected parallax decreases from 0.13066 to 0.11938\,mas, yielding a higher Galactocentric velocity and a nominal orbit passing closer to the GC. However, $\punb$ remains slightly below 0.5. Its catalogued XP metallicity is $\mathrm{[M/H]}=-0.38$, and SpecCLIP yields $\mathrm{[Fe/H]}=-1.62\pm0.14$.

For source 4094201527955913856 \citep{Liao2023}, the RV changes from $-677.2\pm10.9\,\kms$ to $-119.9\pm54.7\,\kms$, reducing its Galactocentric velocity from 663 to $227\,\kms$ and increasing its nominal closest approach to the GC from 250\,pc to 3.11\,kpc. The DR4 measurements no longer support its HVS classification or possible GC origin. Its catalogued XP metallicity is $\mathrm{[M/H]}=+0.25$, and SpecCLIP yields $\mathrm{[Fe/H]}=-1.38\pm0.25$.

For source 3126801097033888768 \citep{Marchetti2022}, adopting the DR3 RV of $686.5\pm13.8\,\kms$ in the absence of a DR4 RV yields nearly unchanged kinematics and orbital properties. Its nominal first disk-crossing radius changes only from 0.906 to 0.908\,kpc. Its catalogued XP metallicity is $\mathrm{[M/H]}=-0.96$, and SpecCLIP yields $\mathrm{[Fe/H]}=-1.86\pm0.07$. Independent spectroscopy is needed to confirm its high RV.

For source 6023361538639059840 \citep{Liao2023}, the corrected parallax increases from 0.14513 to 0.18036\,mas, reducing its median Galactocentric velocity from 518 to $405\,\kms$ and the MC estimate of $\punb$ from 21.75\% to zero. Its orbit remains consistent with a possible GC origin, with $\pmin$ decreasing from 59.25\% to 26.85\%. Its catalogued RVS metallicity is $\mathrm{[M/H]}=-0.84$, and SpecCLIP yields $\mathrm{[Fe/H]}=-0.90\pm0.07$.

For source 1323614710521141120 (DESI-HVS1; \citealp{Deng2026}), we adopt the same DESI DR1 RV \citep{Koposov2026} and spatial density prior of $\rho(r_{\rm GC})\propto r_{\rm GC}^{-3.39}$ \citep{McMillan2017} in both analyses to facilitate a direct comparison with the results of \citet{Deng2026}. The increased DR4 parallax reduces its median heliocentric distance from 3.85 to 2.90\,kpc, favoring a gravitationally bound orbit that remains consistent with a possible GC origin. Its catalogued XP metallicity is $\mathrm{[M/H]}=-1.19$, and DESI yields $\mathrm{[Fe/H]}=-1.64$.

\begin{figure*}
\centering
\includegraphics[width=\textwidth]{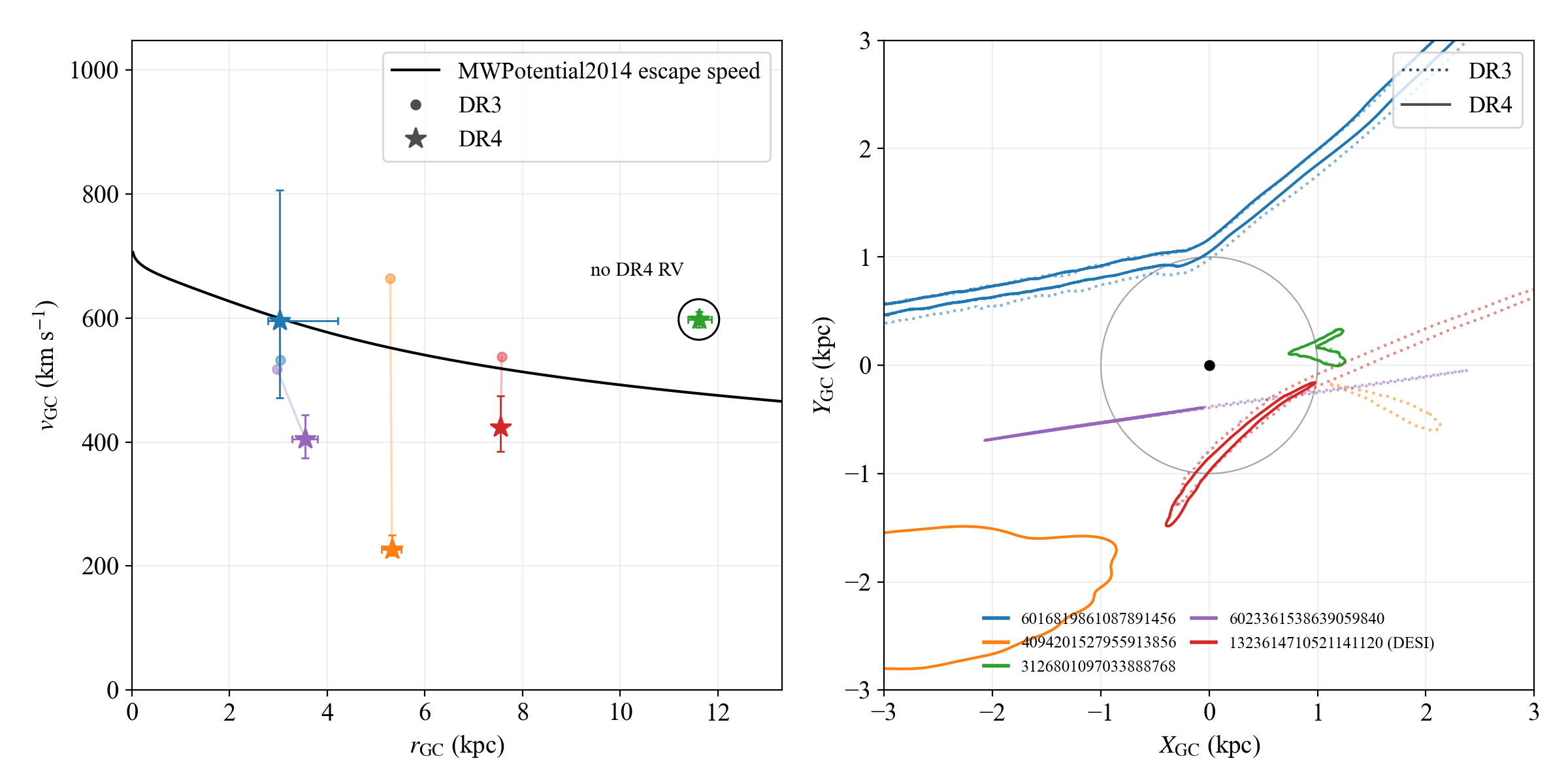}
\caption{
Comparison of the kinematic and orbital properties of four
previously reported HVS candidates using \textit{Gaia} DR3
and DR4 measurements.
The left panel shows their distributions in the
$r_{\rm GC}$--$v_{\rm GC}$ diagram, with the Galactic escape
velocity curve shown for comparison.
The right panel shows the 90\% probability contours of their
first Galactic disk-crossing positions.
For source 3126801097033888768, the DR3 RV is adopted in both analyses because no RV measurement is available in DR4. For source 1323614710521141120, the DESI RV is adopted}
\label{fig:dr3revisit}
\end{figure*}

Figure~\ref{fig:dr3revisit} compares the kinematic and orbital properties of these five candidates inferred from DR3 and DR4. These comparisons highlight the sensitivity of the unbound classification of HVS candidates to revisions in their RVs and parallaxes. Nevertheless, several candidates remain consistent with a possible GC origin despite their reduced inferred velocities. All five candidates have relatively low iron abundances ($\mathrm{[Fe/H]}<-0.8$) based on the SpecCLIP or DESI measurements. Given the low metallicities and revised Galactocentric velocities for these candidates, an association with the high-velocity tail of the GES population cannot be ruled out.

\subsection{A HVS candidate with a possible Sagittarius origin}\label{sec:sgr}

\begin{figure}[htbp]
    \centering
    \includegraphics[width=0.7\columnwidth]{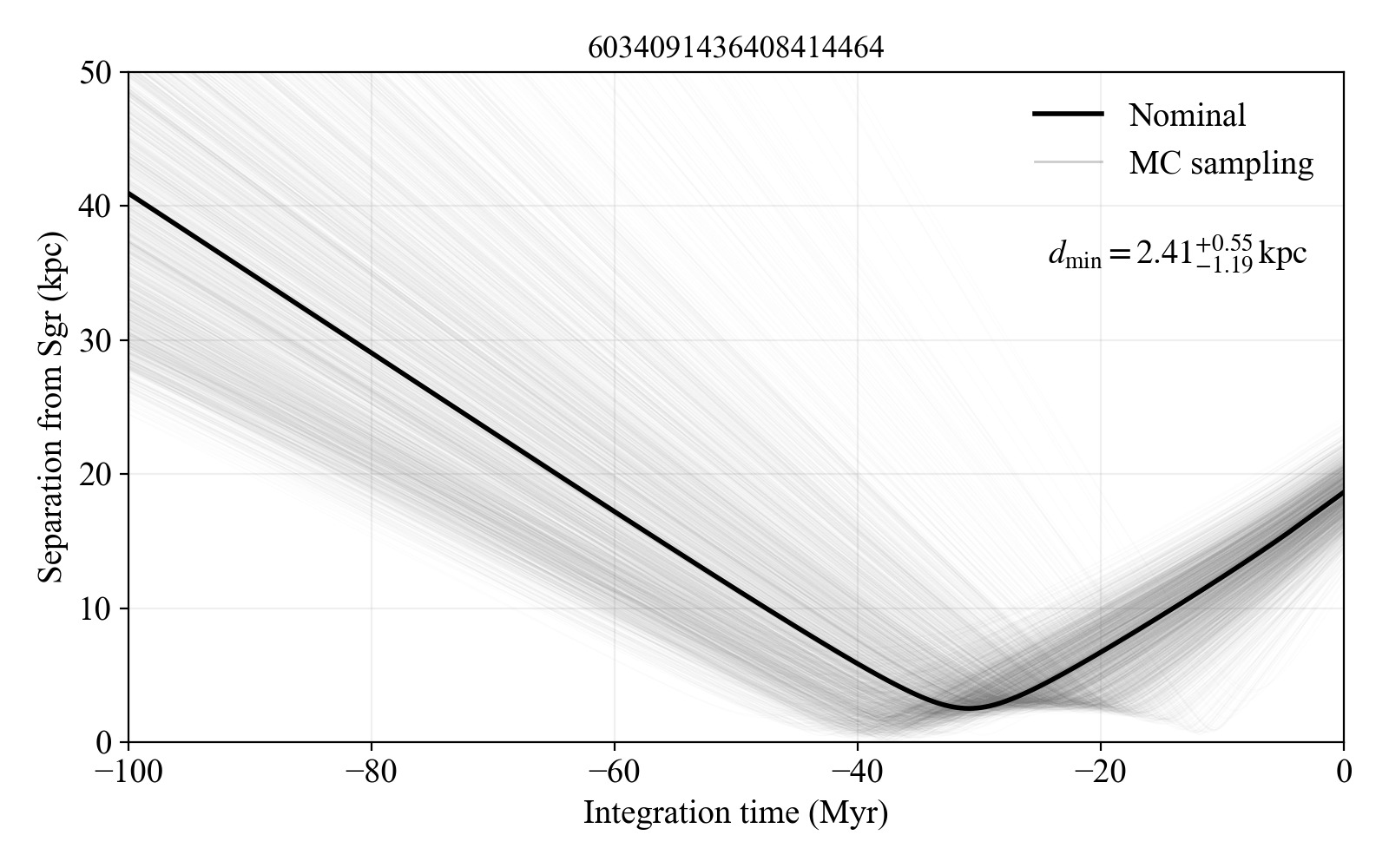}
    \caption{Separation between HVS candidate 6034091436408414464 and Sgr as a function of lookback time, obtained from backward orbital integration.}
    \label{fig:sgr}
\end{figure}

HVSs may also originate from satellite galaxies through various mechanisms \citep{Abadi2009,Huang2021}. Among the 161 HVS candidates, source 6034091436408414464 is the only one whose nominal orbit passes within the physical half-light radius \citep{McConnachie2012} of a Galactic satellite galaxy over the past 100\,Myr. Fig.~\ref{fig:sgr} shows the separation between this candidate and the Sagittarius dwarf spheroidal galaxy (Sgr) as a function of lookback time. Adopting kinematic uncertainties of Sgr from \citet{2018A&A...619A.103F}, the MC realizations yield a minimum separation of $2.41^{+0.55}_{-1.19}$\,kpc at a lookback time of $30.64^{+6.95}_{-8.57}$\,Myr, with a corresponding relative velocity of $565.2^{+158.5}_{-78.0}\,\kms$. 
%Such a high relative velocity is difficult to explain through ordinary tidal stripping, suggesting that a high-velocity ejection mechanism would be required if this candidate originated from Sgr.

The catalogued metallicity of this candidate derived from \textit{Gaia} DR4 XP spectra is $\mathrm{[M/H]}=-0.15$, while SpecCLIP yields $\mathrm{[Fe/H]}=-1.50$. Although its iron abundance is considerably lower than the metallicity peak of Sgr at approximately $-0.5$, it falls within the observed metallicity distribution of Sgr members, which spans approximately $-2.3$ to $0.0$ \citep{Minelli2023}. Its metallicity is therefore compatible with a possible Sgr origin.

\subsection{Sensitivity to Galactic potential and solar parameters}
\label{sec:models}

To examine the sensitivity of our results to the adopted
Galactic potential and solar parameters, we repeat our
kinematic and orbital analyses under the following alternative
assumptions:

\begin{enumerate}
    \item Adopt alternative values for the solar motion: $[U_{\odot},\,V_{\odot},\, W_{\odot}] = [11.10,\,12.24,\,7.25]\,\kms$ \citep{2010MNRAS.403.1829S}.

    \item Adopt a circular velocity at the solar position of
    $V_{\rm c}(R_\odot)=220\,\kms$
    \citep{Bovy2015}.
    
    \item Adopt a Galactocentric distance of the Sun of
    $R_\odot=8.34\,\kpc$ \citep{2014ApJ...783..130R}.

    \item Adopt the Galactic potential \texttt{McMillan17}
    \citep{2017MNRAS.465...76M} instead of
    \texttt{MWPotential2014}.

    \item Include the gravitational potential of the Large
    Magellanic Cloud (LMC), modeled with a Hernquist profile
    \citep{1990ApJ...356..359H}, with a total mass of
    $1.38\times10^{11}\,M_\odot$
    \citep{2019MNRAS.487.2685E} and a scale radius of 16\,kpc.
    These parameters reproduce the measured enclosed mass of
    approximately $1.7\times10^{10}\,M_\odot$ within 8.7\,kpc
    \citep{2014ApJ...781..121V}.
    The present-day position and velocity of the LMC are
    adopted from \citet{2020ApJ...893..121P}.
    The time-dependent gravitational potential of the LMC
    is implemented using \texttt{MovingObjectPotential}.
\end{enumerate}

\begin{figure*}
    \centering
    \includegraphics[width=\textwidth]{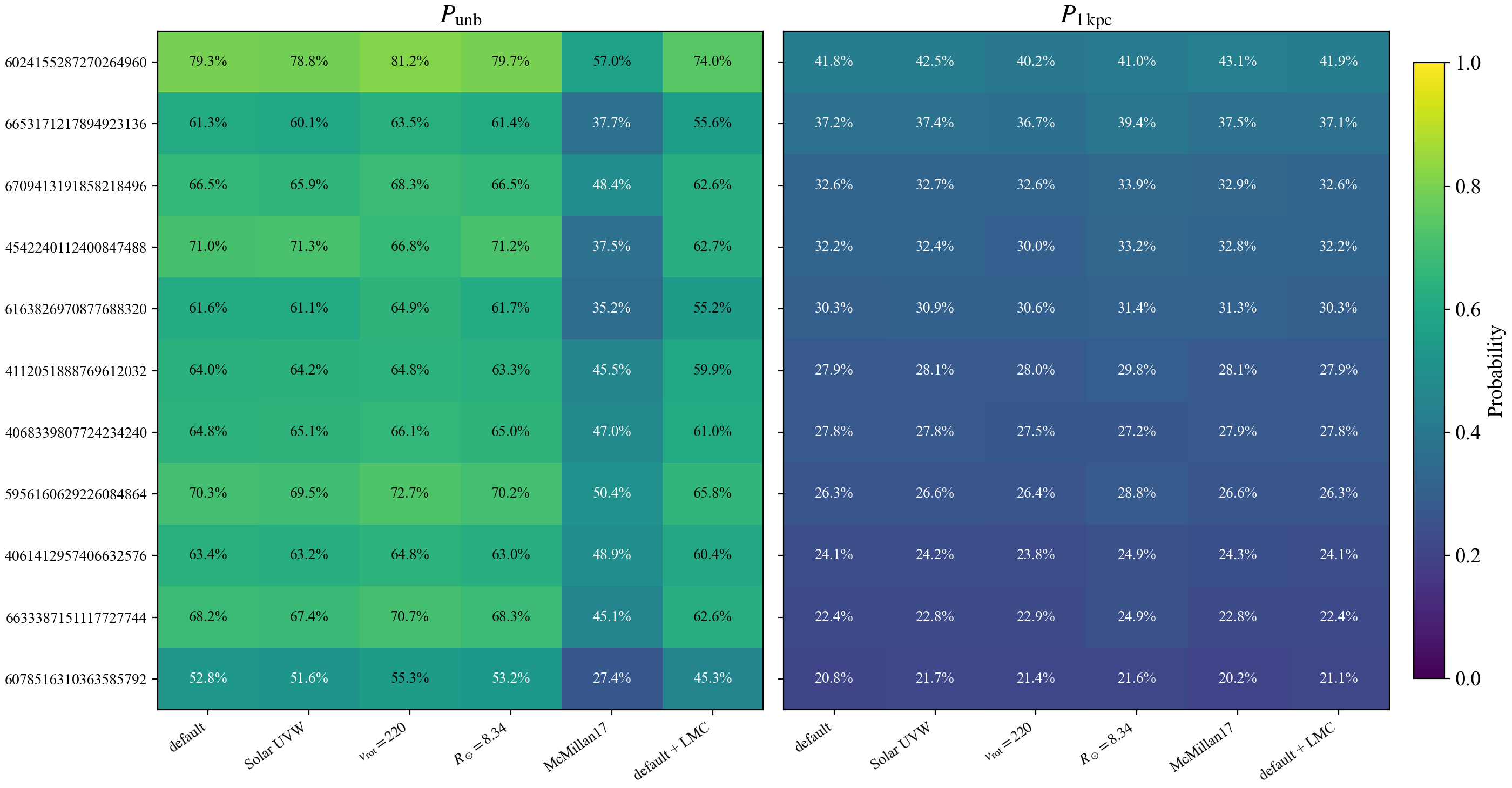}
    \caption{
    Comparison of the inferred unbound probabilities ($\punb$)
    and GC-originated probabilities ($\pmin$) of the 11 HVS
    candidates under different assumptions about the Galactic
    potential and solar parameters.}
    \label{fig:assumptions}
\end{figure*}

For each test, we use the same 2000 MC realizations and
integrate the orbits backward in time over 100\,Myr.
Fig.~\ref{fig:assumptions} compares the resulting
$\punb$ and $\pmin$ values under the different assumptions.
Most of our results remain robust against these variations.
The main systematic difference is that $\punb$ decreases for all candidates when a more massive Galactic potential is adopted, owing to the higher escape velocities predicted by this model.

\section{Summary and Conclusions}\label{sec:conclusions}

We have conducted a systematic search for HVS candidates using \textit{Gaia} DR4, examining the reliability of their RVs and parallaxes through visual inspection of RVS spectra and analysis of epoch astrometry. Our main findings are as follows.

\begin{enumerate}

    \item From 84,325,724 sources with RV measurements, we select 727 nominally unbound candidates after quality cuts. Visual inspection of their RVS spectra yields 161 candidates with clearly identifiable Ca II triplet absorption lines consistent with their catalog RVs, all having $\punb>0.5$.

    \item Backward orbital integration identifies 11 candidates with $\pmin>0.2$, five of which have MC-sampled disk-crossing positions within 100\,pc of the GC, constituting our gold sample. Notably, orbital solutions tracing back to the immediate vicinity of the GC are found among both gravitationally bound and unbound MC realizations. We also identify one candidate possibly associated with the Sagittarius dwarf spheroidal galaxy.

    \item Isochrone fitting incorporating star-pair reddening estimates provides additional distance constraints for the 11 candidates. Although some candidates are reclassified as gravitationally bound, all remain consistent with a possible GC origin.

    \item Using epoch astrometry, we identify signatures of potential astrometric contamination from nearby sources. Refitting the astrometric solutions after excluding transits with large AL residuals substantially changes the inferred distances and velocities of some candidates, while their reconstructed orbits remain consistent with a possible GC origin.

    \item Metallicity estimates derived independently from XP and RVS spectra are broadly consistent, yielding $[\mathrm{Fe/H}]<-0.5$ for all 11 candidates. Their inferred $[\mathrm{M/H}]$ are, on average, $0.32$ dex lower than the catalogued GSP-Phot metallicities. 

    \item Revisiting five previously reported DR3 HVS candidates reveals significant changes in their inferred kinematics due to revisions in RVs or parallaxes, highlighting the importance of reliable measurements.

    \item Our results are largely robust against variations in the Galactic potential and solar parameters and the inclusion of the LMC, although adopting a more massive Galactic potential systematically reduces $\punb$.

\end{enumerate}

Our results highlight the importance of direct spectroscopic examination and epoch astrometric analysis in identifying reliable HVS candidates. Their orbital compatibility with a possible GC origin is more robust than their unbound classification. The 11 candidates, particularly the five in the gold sample, are promising targets for follow-up observations to investigate the stars ejected from the GC.

\section*{Acknowledgments}
This work is supported by the National Key R\&D Program of China No. 2025YFF0510603 and 2024YFA1611903, the Fundamental Research Funds for the Central Universities (grant Nos. 118900M122, E5EQ3301X2, and E4EQ3301X2), the National Natural Science Foundation of China (NSFC grant No. 12422303), Beijing Natural Science Foundation (no. 1242016) and the science research grants from the China Manned Space Project. This work was partially supported by Talents Program (24CE-YS-08) and the Popular Science Project (24CD012) of Beijing Academy of Science and Technology.

This work has made use of data from the European Space Agency (ESA) mission {\it Gaia} (\url{https://www.cosmos.esa.int/gaia}), processed by the {\it Gaia} Data Processing and Analysis Consortium (DPAC, \url{https://www.cosmos.esa.int/web/gaia/dpac/consortium}). Funding for the DPAC has been provided by national institutions, in particular the institutions participating in the {\it Gaia} Multilateral Agreement.

\bibliographystyle{aasjournal}
\bibliography{references}
\end{document}